\documentclass[pdflatex,iicol,sn-mathphys-num]{sn-jnl}
\usepackage{graphicx,booktabs,tabularx}
\usepackage{amsmath,amssymb}
\usepackage{microtype}
\usepackage{xurl}
\usepackage{etoolbox}
\newcommand{\TriPre}{\textsc{TriPre-GW}}
\allowdisplaybreaks[2]
\hypersetup{pdftitle={TriPre-GW for data simulation and preprocessing in space-based gravitational-wave detectors},pdfauthor={Pan-Pan Wang and Cheng-Gang Shao},colorlinks=true,linkcolor=blue,citecolor=blue,urlcolor=blue}
\patchcmd{\abstractheadfont}{\bfseries}{\mdseries\unboldmath}{}{}
\apptocmd{\abstractfont}{\mdseries\unboldmath}{}{}
\begin{document}
\articletype{Regular Article -- Computing, Software and Data Science}
\makeatletter
\patchcmd{\ArtType}{\box\artcatbox}{\copy\artcatbox}{}{}
\patchcmd{\@maketitle}{\vskip21pt}{\vskip4pt}{}{}
\patchcmd{\@maketitle}{\vskip24pt}{\vskip9pt}{}{}
\patchcmd{\@maketitle}{\vskip24pt}{\vskip12pt}{}{}
\patchcmd{\@maketitle}{\vskip36pt}{\vskip14pt}{}{}
\patchcmd{\@maketitle}{Corresponding author(s). E-mail(s):}{Corresponding author\enspace}{}{}
\makeatother
\title[TriPre-GW]{TriPre-GW for data simulation and preprocessing in space-based gravitational-wave detectors}
\author[1]{\fnm{Pan-Pan} \sur{Wang}}
\author*[2,3]{\fnm{Cheng-Gang} \sur{Shao}}\email{cgshao@hust.edu.cn}
\renewcommand{\corrauthemail}{\href{mailto:cgshao@hust.edu.cn}{cgshao@hust.edu.cn}}
\affil[1]{\orgdiv{College of Physics}, \orgname{Chongqing University}, \orgaddress{\city{Chongqing} \postcode{401331}, \country{China}}}
\affil[2]{\orgdiv{School of Physics and Optoelectronic Engineering}, \orgname{Yangtze University}, \orgaddress{\mbox{\city{Jingzhou} \postcode{434023}, \country{China}}}}
\affil[3]{\orgdiv{National Gravitation Laboratory, MOE Key Laboratory of Fundamental Physical Quantities Measurement, School of Physics}, \orgname{Huazhong University of Science and Technology}, \orgaddress{\city{Wuhan} \postcode{430074}, \country{People's Republic of China}}}

\abstract{
\mdseries\unboldmath
Space-based gravitational-wave (GW) detectors rely on optical and auxiliary measurements to separate GW signals from instrumental noise. We present TriPre-GW, a simulation and preprocessing framework for triangular space-based GW detectors. It connects five types of optical readout to time-delay interferometry (TDI) through consistent clock coordinates and Doppler-weighted delay operators. The same ordered optical paths determine how the science measurements, clock-transfer observables and angular readouts enter each combination. The resulting preprocessing algorithm applies to all geometric TDI combinations. We illustrate the algorithm with two days of simulated Laser Interferometer Space Antenna (LISA) data. For a Beacon-type combination with zero pseudorandom noise (PRN) ranging errors and zero constant ranging biases, clock calibration reduces the root-mean-square fractional-frequency output by a factor of 8.46 over 2--5~mHz. Subsequent tilt-to-length subtraction reduces the output by a factor of 5.15 over 10--100~mHz, with a root-mean-square coupling-coefficient error of $3.35\times10^{-5}\,\mathrm{m/rad}$. We compare the directional responses and noise spectra of 45 representative geometric TDI combinations at 1~mHz. We further investigate GW signal recovery using six representative TDI combinations from the Sagnac, Relay, Monitor, Michelson, and Beacon families. The maximum absolute relative deviation of the recovered strain amplitude from the injected value is $2.61\%$. Differencing the calibrated outputs of two simulations with identical noise realizations, with and without GW injection, reduces this deviation to below $0.1\%$.
}
\keywords{space-based gravitational-wave detectors, instrument simulation, time-delay interferometry, clock-noise calibration, tilt-to-length coupling}
\maketitle

\section{Introduction}\label{sec:intro}
Space-based gravitational-wave (GW) detectors will open the millihertz band to observations of compact objects, galactic structure, and the early Universe~\cite{AmaroSeoane2017LISA,AmaroSeoane2023Astrophysics}. The long inspiral times of sources in this band allow their phase evolution and the changing detector response to be measured over many orbital cycles. Galactic compact binaries, particularly double white dwarfs, provide both individually resolvable sources and an unresolved foreground, with several verification binaries already identified through electromagnetic observations~\cite{Lamberts2019DWD,Kupfer2018Verification}. Massive-black-hole binaries probe the assembly of black holes and the evolution of their host galaxies~\cite{Klein2016MBHB}, while extreme-mass-ratio inspirals carry detailed information about orbital dynamics in the strong gravitational field near massive black holes~\cite{Babak2017EMRI}. Stochastic backgrounds can reveal populations of unresolved sources and may constrain processes in the early Universe, including cosmological phase transitions~\cite{AdamsCornish2014SGWB,Caprini2016PhaseTransitions,Auclair2023Cosmology}. These observations also provide tests of gravity and fundamental physics, and massive-black-hole binaries can act as standard sirens to constrain cosmic expansion~\cite{Arun2022Fundamental,Tamanini2016StandardSirens}. Extracting this information requires a reliable connection between the measured optical signals and the GW observables used in scientific analysis.

The principal mission concepts employ three spacecraft in a triangular constellation. LISA adopts a heliocentric configuration with a nominal arm length of $2.5\times10^9\,\mathrm{m}$~\cite{LISAStudyTeam2024Definition}. Taiji also follows a heliocentric orbit, with nominal $3\times10^9\,\mathrm{m}$ arms~\cite{Luo2021Taiji}. TianQin instead uses a geocentric constellation with an arm scale of $1.7\times10^8\,\mathrm{m}$~\cite{Luo2016TianQin,Mei2021TianQin}. Joint observations by heliocentric missions also motivate studies of a LISA--Taiji network~\cite{Ruan2020LISATaiji}. Freely falling test masses provide inertial references, drag-free control reduces disturbances from spacecraft motion, and heterodyne interferometry measures the laser-link phase evolution. Unequal, evolving arms prevent direct common-mode rejection of laser-frequency noise. Time-delay interferometry (TDI) restores this cancellation by combining one-way measurements evaluated at appropriately delayed events~\cite{Armstrong1999TDI,Tinto2002TDI,TintoDhurandhar2021Review,WangShao2024Review}. Algebraic and geometric constructions provide complementary ways to identify the required combinations for moving constellations~\cite{Dhurandhar2002Algebraic,Tinto2004Moving,Vallisneri2005Geometric,Wang2022Geometric}. Laboratory experiments have demonstrated the TDI cancellation principle~\cite{deVine2010Experiment}. The inter-spacecraft science interferometers provide the carrier-phase measurements containing the GW response. Local reference, test-mass, sideband, ranging, and angular measurements provide the auxiliary information required to construct and calibrate a TDI observable.

These raw measurements contain laser-frequency fluctuations, test-mass acceleration, optical-path and readout noise, clock jitter, and angular motion in addition to the GW signal~\cite{BayleHartwig2023Unified}. Different noise sources require different auxiliary measurements and cancellation mechanisms. Local reference and test-mass interferometers allow optical-bench motion and the additional local laser degrees of freedom to be removed before TDI. Optical sidebands transfer clock information between spacecraft and support the calibration of clock noise in the delayed combinations~\cite{TintoHartwig2018Clock,HartwigBayle2021Clock,Wang2021Clock}. Pseudorandom-noise ranging supplies delay information, while ranging sensor fusion, Kalman filtering, and TDI-based ranging provide complementary approaches to determining the relevant time arguments~\cite{Tinto2005TDIR,Wang2014FirstStage,Reinhardt2024Ranging,PageLittenberg2021BayesianTDI,PageLittenberg2023Orbiting}. Differential wavefront sensing measures angular motion that couples into optical path length and enables tilt-to-length (TTL) noise estimation and subtraction~\cite{Paczkowski2022TTL,George2023TTL,Wanner2024TTLModel,Hartig2025TTLSignals,Chen2025TTL}. These operations are coupled through their use of the same clocks, delays, and sampled data. In particular, filtering and decimation before TDI can leave laser-noise residuals when their order relative to a time-dependent delay is changed~\cite{Bayle2019Filters,Staab2024Onboard}.

Numerical tools have developed alongside the measurement models needed to connect these inputs to scientific observables. Synthetic LISA simulates one-way responses and instrumental fluctuations for TDI studies~\cite{Vallisneri2005SyntheticLISA}, while LISACode provides a scientific simulator linking constellation, instrument, and interferometric measurements~\cite{Petiteau2008LISACode}. The unified LISA measurement model underlies two complementary implementations, LISANode and LISA Instrument, which incorporate clock coordinates, optical beatnotes, auxiliary measurements, and onboard processing~\cite{BayleHartwig2023Unified}. PyTDI supplies symbolic combinations and their numerical evaluation and accepts measurements and delays from these simulators~\cite{PyTDIDocumentation,Hartwig2022Unsynchronized}. Modular tools for orbits, GW response, instrument simulation, and TDI have also been connected in an end-to-end LISA analysis pipeline~\cite{Bayle2023EndToEnd}. For Taiji, the \textit{Triangle} toolkit includes an instrument simulator within a broader detection and analysis framework~\cite{Du2026Triangle}. TianQin has developed TQTDI together with the high-precision orbit propagator TQPOP. TQTDI synthesizes beatnote measurements and studies TDI and the filtering of orbital Doppler contributions for geocentric constellations~\cite{Zheng2023TQTDI}. GWSpace provides a complementary science-data simulator for TianQin, LISA, and Taiji, using a common solar-system-barycentric coordinate system to support joint simulations~\cite{Li2025GWSpace}. Together, these packages establish a practical setting for testing preprocessing with correlated optical and auxiliary measurements. Their development highlights the need to describe not only the noise-cancellation equations but also the timing conventions, sampling operations, and calibration data through which those equations are realized.

In this work, we develop \TriPre{}, a framework for data simulation and preprocessing in space-based GW detectors. We describe the five types of optical readout within a common phase convention and relate them to frequency data using Doppler-weighted delay operators. The framework combines orbital geometry, plus and cross link responses, instrumental-noise generation, filtering and resampling, sideband-assisted pseudorange reconstruction, intermediate-observable formation, geometric TDI, clock calibration, and TTL subtraction. We use a LISA constellation to demonstrate the complete sequence and compare both the ranging errors and the total output spectra at successive stages. The preprocessing algorithm applies to all geometric TDI combinations. We illustrate its use with 45 representative combinations, evaluate their directional responses and clock-noise contributions at the injection frequency, and compare the calibrated Beacon and Michelson spectra for the same source.

The remainder of this paper is organized as follows. Section~\ref{sec:measurement} defines the constellation geometry, clock and delay conventions, optical measurements, and auxiliary-data preprocessing. Section~\ref{sec:noise} presents the plus and cross responses, instrumental-noise model, laser-noise suppression by TDI, clock calibration, TTL subtraction, and digital processing. Section~\ref{sec:results} describes the LISA simulation and compares the intermediate and final outputs. Section~\ref{sec:conclusion} summarizes the results and the scope of the framework.

\section{Measurement model and basic conventions}\label{sec:measurement}
\subsection{Constellation geometry and light propagation}
\begin{figure}[!tbp]
\centering\includegraphics[width=.91\linewidth]{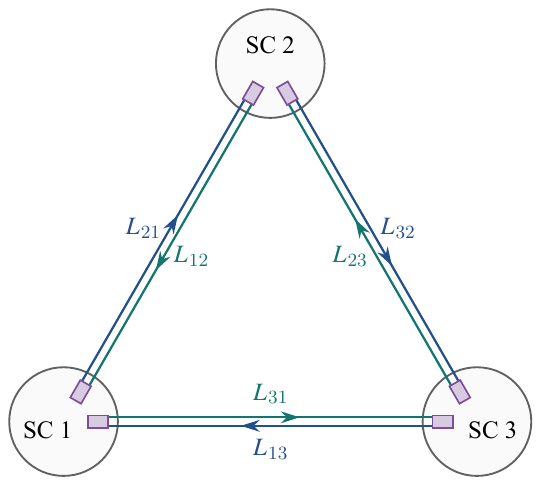}
\caption{The six directed arm lengths of a triangular constellation. Each purple rectangle represents an optical bench inside its spacecraft. Each arrow follows the light from emission to reception. Thus $L_{12}$ labels the beam received by spacecraft 1 and $L_{21}$ its counter-propagating counterpart}
\label{fig:constellation}
\end{figure}

A triangular interferometer has two optical benches on each spacecraft. We use the receiver-first convention throughout. The measurement made on spacecraft $i$ of light emitted by spacecraft $j$ carries the indices $ij$~\cite{BayleHartwig2023Unified,Wang2021Clock}. The bench on $i$ facing $j$ receives this light. Its companion on $i$ faces the third spacecraft $k$. At a reception epoch $t$, let $L_{ij}(t)=c_0d_{ij}^{R}(t)$ be the distance travelled by the light from $j$ to $i$, where $c_0$ is the speed of light and $d_{ij}^{R}$ is the one-way propagation time. The three spacecraft exchange light over six directed optical links. Figure~\ref{fig:constellation} shows their six one-way propagation distances. The counter-propagating beams between spacecraft 1 and 2 have lengths $L_{12}$ and $L_{21}$. The other two pairs are $L_{23}$ and $L_{32}$, and $L_{31}$ and $L_{13}$. Spacecraft motion allows $L_{ij}(t)$ and $L_{ji}(t)$ to differ at a common reception epoch.

The constellation geometry is specified by the spacecraft positions, velocities, and accelerations. Heliocentric configurations such as LISA and Taiji follow the Sun on approximately annual orbits, whereas the TianQin triangle is formed by three geocentric spacecraft. These choices determine the variation of the arm lengths and the orientation of the detector relative to a GW. The numerical example considered below uses the LISA configuration. Its trajectories are propagated in a rotating frame about a heliocentric reference orbit, with Newtonian solar and planetary accelerations evaluated from ephemerides. The relative trajectories are then expressed in a frame centred on the constellation. This supplies the slowly varying geometry for both light propagation and the link response.

\begin{figure}[!tbp]
\centering
\includegraphics[width=.98\linewidth]{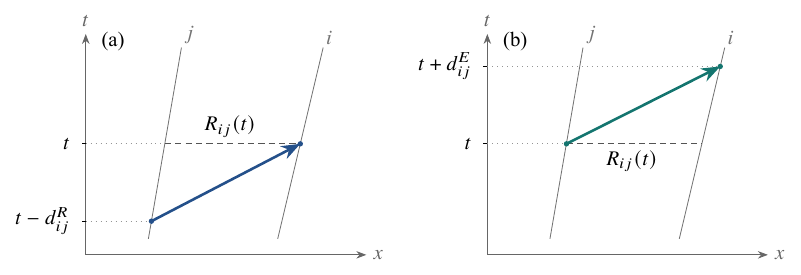}
\caption{One-way light propagation from spacecraft $j$ to $i$ in a schematic space--time diagram, with one spatial coordinate $x$. The inclined grey lines are spacecraft worldlines. In (a), reception is fixed at $t$ and the emission event lies at $t-d_{ij}^{R}(t)$, giving the distance $L_{ij}(t)=c_0d_{ij}^{R}(t)$. In (b), emission is fixed at the same reference epoch $t$ and reception occurs at $t+d_{ij}^{E}(t)$, giving the distance $c_0d_{ij}^{E}(t)$. The horizontal dashed line shows the simultaneous separation $R_{ij}(t)$ in both constructions}
\label{fig:propagation}
\end{figure}

The distinction between an instantaneous separation and a propagation distance is illustrated in Fig.~\ref{fig:propagation}. Let $\boldsymbol x_i(t)$, $\boldsymbol u_i(t)$, and $\boldsymbol A_i(t)$ denote position, velocity, and acceleration in SI units. Define
\begin{equation}
 \boldsymbol R_{ij}=\boldsymbol x_i-\boldsymbol x_j,\;
 R_{ij}=|\boldsymbol R_{ij}|,\;
 \boldsymbol N_{ij}=\boldsymbol R_{ij}/R_{ij}.
 \label{eq:geometric-separation}
\end{equation}
The received link $j\rightarrow i$ propagates along $\boldsymbol N_{ij}$ in the instantaneous-arm approximation. We use the propagation-direction convention of Ref.~\cite{Wang2021Clock}, so that the projection vectors in the measurement equations satisfy $\boldsymbol n_{ij}=\boldsymbol N_{ij}$ and $\boldsymbol n_{ji}=-\boldsymbol n_{ij}$ at a common epoch. Directed light travel times remain different because the spacecraft move during propagation.

With the reception event fixed at $t_i$, the light time $d_{ij}^{R}$ satisfies the kinematic propagation equation
\begin{align}
 c_0d_{ij}^{R}
 &=|\boldsymbol x_i(t_i)-\boldsymbol x_j(t_i-d_{ij}^{R})|\nonumber\\*
 &\simeq|\boldsymbol R_{ij}(t_i)+\boldsymbol u_j(t_i)d_{ij}^{R}
              -\tfrac12\boldsymbol A_j(t_i)(d_{ij}^{R})^2|.
 \label{eq:reception-implicit}
\end{align}
The first-order solution is $c_0d_{ij}^{R}\simeq R_{ij}+\boldsymbol R_{ij}\cdot\boldsymbol u_j/c_0$. Substituting this result back into the norm gives
\begin{align}
 c_0d_{ij}^{R}&\simeq R_{ij}+\frac{\boldsymbol R_{ij}\cdot\boldsymbol u_j}{c_0}
 +\frac{R_{ij}|\boldsymbol u_j|^2}{2c_0^2}
 \notag\\*
 &\quad{}+\frac{(\boldsymbol R_{ij}\cdot\boldsymbol u_j)^2}{2R_{ij}c_0^2}
 -\frac{R_{ij}\boldsymbol R_{ij}\cdot\boldsymbol A_j}{2c_0^2}.
 \label{eq:reception-lighttime}
\end{align}
With the emission event fixed at $t_j$, it is instead the receiver position that must be advanced,
\begin{align}
 c_0d_{ij}^{E}
 &=|\boldsymbol x_i(t_j+d_{ij}^{E})-\boldsymbol x_j(t_j)|\nonumber\\*
 &\simeq|\boldsymbol R_{ij}(t_j)+\boldsymbol u_i(t_j)d_{ij}^{E}
              +\tfrac12\boldsymbol A_i(t_j)(d_{ij}^{E})^2|,
 \label{eq:emission-implicit}\\
 c_0d_{ij}^{E}&\simeq R_{ij}+\frac{\boldsymbol R_{ij}\cdot\boldsymbol u_i}{c_0}
 +\frac{R_{ij}|\boldsymbol u_i|^2}{2c_0^2}
 \notag\\*
 &\quad{}+\frac{(\boldsymbol R_{ij}\cdot\boldsymbol u_i)^2}{2R_{ij}c_0^2}
 +\frac{R_{ij}\boldsymbol R_{ij}\cdot\boldsymbol A_i}{2c_0^2}.
 \label{eq:emission-lighttime}
\end{align}
The first-order emission result is $c_0d_{ij}^{E}\simeq R_{ij}+\boldsymbol R_{ij}\cdot\boldsymbol u_i/c_0$. Every quantity on a right-hand side is evaluated at its specified reception or emission epoch. At the order used to calculate the light-time rates,
\begin{align}
 \frac{\mathrm d d_{ij}^{R}}{\mathrm dt_i}
 &\simeq\frac{\boldsymbol N_{ij}\cdot(\boldsymbol u_i-\boldsymbol u_j)}{c_0}
 \notag\\*
 &\quad{}+\frac{(\boldsymbol u_i-\boldsymbol u_j)\cdot\boldsymbol u_j+\boldsymbol R_{ij}\cdot\boldsymbol A_j}{c_0^2},\label{eq:reception-rate}\\
 \frac{\mathrm d d_{ij}^{E}}{\mathrm dt_j}
 &\simeq\frac{\boldsymbol N_{ij}\cdot(\boldsymbol u_i-\boldsymbol u_j)}{c_0}
 \notag\\*
 &\quad{}+\frac{(\boldsymbol u_i-\boldsymbol u_j)\cdot\boldsymbol u_i+\boldsymbol R_{ij}\cdot\boldsymbol A_i}{c_0^2}.\label{eq:emission-rate}
\end{align}
These are two time tags of the same physical propagation event, related by $t_i=t_j+d_{ij}^{E}(t_j)$. In particular, $c_0d_{ij}^{E}(t_j)=L_{ij}(t_i)$ at these paired events. At the same numerical epoch, the two constructions generally give different distances. For the response and delay calculations below, positions are expressed in light-seconds, $\boldsymbol r_i=\boldsymbol x_i/c_0$, with the simultaneous geometric light time $T_{ij}^{\rm g}=R_{ij}/c_0=T_{ji}^{\rm g}$, $\boldsymbol v_i=\boldsymbol u_i/c_0$, and $\boldsymbol a_i=\boldsymbol A_i/c_0$. The propagation model includes the displayed kinematic terms and does not add a separate gravitational propagation delay.

\subsection{Phase observables and their normalized-frequency counterparts}
\label{subsec:v3_phase_observables}

We describe the carrier, sideband, test-mass, and reference readouts in a common phase convention. The optical projections and bench labels follow the measurement equations in Ref.~\cite{Wang2021Clock}.  Spacecraft \(i\) is the
receiver, \(j\) is the remote transmitter, and \(k\) labels the third spacecraft seen from
spacecraft \(i\).  The optical-bench \(ij\) faces spacecraft \(j\).  The laser
phase \(p_{ij}\), GW phase response \(h_{ij}^{(\phi)}\), optical
readout noise \(N_{ij}^{\rm opt}\), backlink phase noise \(\mu_{ij}\), and the
measured phases below are in cycles.  The clock time error \(q_i\), modulation
timing error \(m_{ij}\), test-mass displacement \(\boldsymbol\delta_{ij}\), and
optical-bench displacement \(\boldsymbol\Delta_{ij}\) are expressed in seconds.
The latter two are equivalent light-travel-time displacements.  The unit vector
\(\boldsymbol n_{ij}\) points from emitting spacecraft $j$ to receiving spacecraft $i$, as defined in Eq.~\eqref{eq:geometric-separation}.  The optical carrier
and modulation frequencies generated on bench \(ij\) are the local nominal
frequencies \(\nu_{ij}\) and \(\nu_{ij}^{\rm m}\), respectively. The frequency \(\nu_0\)
introduced below is the common optical reference used only for normalization.

\begin{figure*}[!tbp]
\centering
\includegraphics[width=.92\linewidth]{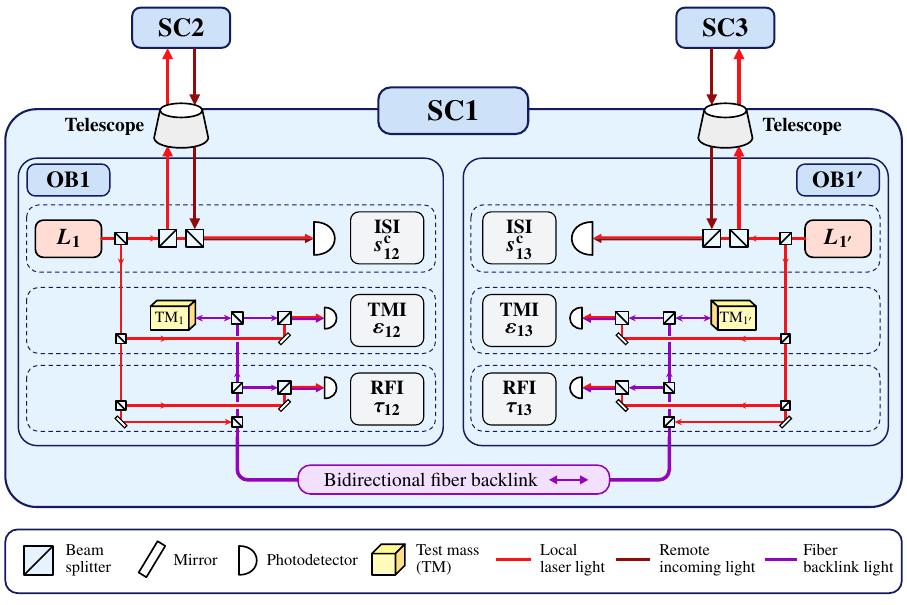}
\caption{Optical readouts on spacecraft~1. OB1 (laser $L_1$) faces spacecraft~2 and OB$1^{\prime}$ (laser $L_{1^{\prime}}$) faces spacecraft~3. The backlink beam reflects from the local test mass in the TMI ($\varepsilon_{ij}$) and reaches the RFI directly~\cite{Wang2021Clock}. Two-color arrows show the fields combined at each photodetector. The ISI and RFI provide both the carrier readouts shown ($s_{ij}^{\rm c}$ and $\tau_{ij}$) and the sideband readouts ($s_{ij}^{\rm sb}$ and $\tau_{ij}^{\rm sb}$)~\cite{BayleHartwig2023Unified}. Unused ports are omitted}
\label{fig:mosa-readouts}
\end{figure*}

Figure~\ref{fig:mosa-readouts} shows the two optical benches on spacecraft~1. A bench facing spacecraft~$j$ combines the incoming beam from $j$ with its local laser in the interspacecraft interferometer (ISI). The test-mass interferometer (TMI) and the reference interferometer (RFI) both compare the local laser with light from the adjacent bench on the same spacecraft. In the convention of Eq.~\eqref{eq:v3_testmass}, the adjacent beam reflects from the local test mass in the TMI. It reaches the RFI directly~\cite{Wang2021Clock,Wang2023Sensitivity}.

The deterministic clock-coordinate map is taken to be affine,
\begin{equation}
  \tau_i(t)=x_{i0}+(1+y_i)t,
  \label{eq:v3_affine_clock_map}
\end{equation}
where \(t\) is coordinate time, \(x_{i0}\) is the initial clock offset in
seconds, and \(y_i\) is the constant fractional clock-rate offset.  The random
clock time error \(q_i\) is injected independently in the phasemeter and ranging
observables.  Thus the
coordinate transformation in \(\mathfrak d_{ij}^{\rm R}\) and the stochastic
term \(\mathcal D_{ij}^{(\phi)}q_j-q_i\) describe different effects and are not
double counted.

For a phase time series, the reception-time delay operator is
\begin{equation}
  \bigl(\mathcal D_{ij}^{(\phi)}x\bigr)(u)
  =x\!\left[u-\mathfrak d_{ij}^{\rm R}(u)\right],
  \label{eq:v3_phase_delay}
\end{equation}
where \(u=\tau_i\) is the receiving clock coordinate and
\(\mathfrak d_{ij}^{\rm R}\) is the one-way pseudorange expressed in that
coordinate.  It is the difference between the reception-clock reading and the transmitting-clock reading at the associated emission event. It therefore combines the coordinate light time \(d_{ij}^{\rm R}\) with the deterministic relative clock offset.  The carrier, test-mass, and reference-interferometer beat frequencies
are
\begin{align}
 a_{ij}
 &=\bigl(1-\dot{\mathfrak d}_{ij}^{\rm R}\bigr)\nu_{ji}-\nu_{ij},\notag\\*
 b_{ij}&=\nu_{ik}-\nu_{ij},
 \label{eq:v3_beat_carrier_ref}\\
 c_{ij}
 &=\bigl(1-\dot{\mathfrak d}_{ij}^{\rm R}\bigr)
   \bigl(\nu_{ji}+\nu_{ji}^{\rm m}\bigr)
   \notag\\*
 &\quad{}-\bigl(\nu_{ij}+\nu_{ij}^{\rm m}\bigr).
 \label{eq:v3_beat_sideband}
\end{align}
Here and below the overdot denotes differentiation with respect to the stated
reception-clock coordinate.

The five phase readouts are
\begin{align}
 s_{ij}^{\rm c}
 ={}&h_{ij}^{(\phi)}
   +\mathcal D_{ij}^{(\phi)}p_{ji}-p_{ij}-a_{ij}q_i
   \notag\\*
 &\quad{}+\nu_{ji}\!\Bigl[
       \mathcal D_{ij}^{(\phi)}
       \bigl(\boldsymbol n_{ij}\!\cdot\!\boldsymbol\Delta_{ji}\bigr)
       \notag\\*
 &\qquad{}+\boldsymbol n_{ji}\!\cdot\!\boldsymbol\Delta_{ij}
     \Bigr]
   \notag\\*
 &\quad{}+N_{ij}^{\rm opt}
   +\int^{u}a_{ij}(u')\,\mathrm du',
 \label{eq:v3_science_carrier}\\
 s_{ij}^{\rm sb}
 ={}&h_{ij}^{(\phi)}
   +\mathcal D_{ij}^{(\phi)}p_{ji}-p_{ij}-c_{ij}q_i
   \notag\\*
 &\quad{}+\bigl(\nu_{ji}+\nu_{ji}^{\rm m}\bigr)\!\Bigl[
       \mathcal D_{ij}^{(\phi)}
       \bigl(\boldsymbol n_{ij}\!\cdot\!\boldsymbol\Delta_{ji}\bigr)
       \notag\\*
 &\qquad{}+\boldsymbol n_{ji}\!\cdot\!\boldsymbol\Delta_{ij}
     \Bigr]
   \notag\\*
 &\quad{}+N_{ij}^{\rm opt,sb}+\nu_{ji}^{\rm m}\mathcal D_{ij}^{(\phi)}(q_j+m_{ji})
   \notag\\*
 &\quad{}-\nu_{ij}^{\rm m}(q_i+m_{ij})
   +\int^{u}c_{ij}(u')\,\mathrm du',
 \label{eq:v3_science_sideband}\\
 \varepsilon_{ij}
 ={}&p_{ik}-p_{ij}-b_{ij}q_i+\mu_{ij}
   \notag\\*
 &\quad{}-2\nu_{ik}\boldsymbol n_{ji}\!\cdot
       \bigl(\boldsymbol\delta_{ij}-\boldsymbol\Delta_{ij}\bigr)
   \notag\\*
 &\quad{}+\int^{u}b_{ij}(u')\,\mathrm du',
 \label{eq:v3_testmass}\\
 \tau_{ij}
 ={}&p_{ik}-p_{ij}-b_{ij}q_i+\mu_{ij}
   \notag\\*
 &\quad{}+\int^{u}b_{ij}(u')\,\mathrm du',
 \label{eq:v3_reference_carrier}\\
 \tau_{ij}^{\rm sb}
 ={}&p_{ik}-p_{ij}
   -\bigl(b_{ij}+\nu_{ik}^{\rm m}-\nu_{ij}^{\rm m}\bigr)q_i
   +\mu_{ij}
   \notag\\*
 &\quad{}+\nu_{ik}^{\rm m}(q_i+m_{ik})
   \notag\\*
 &\quad{}-\nu_{ij}^{\rm m}(q_i+m_{ij})
 \notag\\*
 &+\int^{u}\bigl(b_{ij}+\nu_{ik}^{\rm m}-\nu_{ij}^{\rm m}\bigr)(u')
       \,\mathrm du'.
 \label{eq:v3_reference_sideband}
\end{align}
Except where their arguments are displayed explicitly, all local terms are evaluated at $u=\tau_i$, and every remote term is evaluated at the time specified by its delay operator. We suppress these arguments in the readout equations for compactness. The superscripts c and sb denote carrier and sideband measurements, while $\varepsilon$ and $\tau$ denote the test-mass and reference readouts, respectively.

The integrated beat-frequency terms retain the deterministic heterodyne phase. The sideband--carrier difference therefore requires consistent treatment of these terms.

The sampled processing chain operates on normalized frequency rather than on
phase.  To keep these two descriptions distinct, define
\begin{equation}
  x^{(f)}(u)=\frac{1}{\nu_0}\frac{\mathrm d x^{(\phi)}(u)}{\mathrm du},
  \qquad
  h_{ij}^{(f)}=\frac{1}{\nu_0}\frac{\mathrm d h_{ij}^{(\phi)}}{\mathrm du},
  \label{eq:v3_phase_to_frequency}
\end{equation}
where \(\nu_0\) is the reference optical frequency.  Differentiating a delayed
phase gives the Doppler-weighted frequency delay~\cite{Tinto2002TDI,Bayle2021Frequency}
\begin{align}
 \frac{1}{\nu_0}\frac{\mathrm d}{\mathrm du}
  \bigl(\mathcal D_{ij}^{(\phi)}x^{(\phi)}\bigr)
 &=\mathcal D_{ij}^{(f)}x^{(f)},
 \notag\\*
 \bigl(\mathcal D_{ij}^{(f)}x\bigr)(u)
 &=J_{ij}(u)x\!\left[u-\mathfrak d_{ij}^{\rm R}(u)\right],
 \label{eq:v3_frequency_delay}
\end{align}
with Doppler Jacobian
\begin{equation}
  J_{ij}(u)=1-V_{ij}(u),
  \qquad
  V_{ij}(u)=\dot{\mathfrak d}_{ij}^{\rm R}(u).
  \label{eq:v3_doppler_jacobian}
\end{equation}
In an ordered product of delay operators, each Doppler Jacobian is evaluated at the epoch reached by the preceding delays. For example, the second Jacobian in \(\mathcal D_{ij}^{(f)}\mathcal D_{jk}^{(f)}\) is evaluated at \(u-\mathfrak d_{ij}^{\rm R}(u)\). This nested time dependence is retained in transporting the data.

If \(f_{\rm c}\) is the clock carrier and
\(\lambda=f_{\rm c}/\nu_0\), the corresponding clock and modulation variables
in normalized-frequency processing are
\begin{equation}
  Q_i=\lambda\dot q_i,
  \qquad
  M_{ij}=\lambda\dot m_{ij}.
  \label{eq:v3_normalized_clock_modulation}
\end{equation}
Thus \(q_i\) in Eqs.~\eqref{eq:v3_science_carrier}--\eqref{eq:v3_reference_sideband}
is a time error, whereas \(Q_i\) is a dimensionless normalized-frequency noise.

\subsection{Sideband clock transfer and PRN-assisted pseudorange}
\label{subsec:v3_sideband_ranging}

The sidebands provide the clock-transfer information for clock-noise calibration~\cite{TintoHartwig2018Clock,HartwigBayle2021Clock}. The two local reference interferometers provide a modulation-noise difference.
Writing the two sideband--carrier differences explicitly gives
\begin{align}
 \tau_{ij}^{\rm sb}(u)-\tau_{ij}(u)&=\nu_{ik}^{\rm m}m_{ik}-\nu_{ij}^{\rm m}m_{ij}+I_i(u),\\
 \tau_{ik}^{\rm sb}(u)-\tau_{ik}(u)&=\nu_{ij}^{\rm m}m_{ij}-\nu_{ik}^{\rm m}m_{ik}-I_i(u),\\
 I_i(u)&=\int^u(\nu_{ik}^{\rm m}-\nu_{ij}^{\rm m})\,\mathrm du'.
\end{align}
Here $I_i$ is the deterministic modulation beat phase. Removing it before differencing yields
\begin{align}
 \Delta m_i(u)&=\frac{\tau_{ij}^{\rm sb}-\tau_{ij}-I_i}{2\nu_{ik}^{\rm m}}
 -\frac{\tau_{ik}^{\rm sb}-\tau_{ik}+I_i}{2\nu_{ik}^{\rm m}}\nonumber\\*
 &=m_{ik}-\frac{\nu_{ij}^{\rm m}}{\nu_{ik}^{\rm m}}m_{ij}.
 \label{eq:v3_delta_m}
\end{align}
Introducing the modified clock error
\begin{equation}
  \widetilde q_i
  =q_i+\frac{\nu_{ij}^{\rm m}}{\nu_{ik}^{\rm m}}m_{ij},
  \qquad
  \widetilde q_i+\Delta m_i=q_i+m_{ik},
  \label{eq:v3_q_tilde}
\end{equation}
separates the transferred clock term from the locally measured modulation-noise
difference.

For the two arm orientations at spacecraft \(i\), the sideband--carrier
differences provide the pseudorange-rate observables
\begin{align}
 \dot r_{ij}
 ={}&\frac{
   \dot s_{ij}^{\rm sb}-\dot s_{ij}^{\rm c}
   -\bigl(\nu_{ji}^{\rm m}-\nu_{ij}^{\rm m}\bigr)}
  {\nu_{ji}^{\rm m}}
  -\mathcal D_{ij}^{(\phi)}\Delta\dot m_j
 \notag\\*
 \simeq{}&
  \mathcal D_{ij}^{(\phi)}\dot{\widetilde q}_j
  -\dot{\widetilde q}_i
  -\dot{\mathfrak d}_{ij}^{\rm R}
   \bigl(1-\dot{\widetilde q}_i\bigr),
 \label{eq:v3_rdot_left}\\
 \dot r_{ik}
 ={}&\frac{
   \dot s_{ik}^{\rm sb}-\dot s_{ik}^{\rm c}
   -\bigl(\nu_{ki}^{\rm m}-\nu_{ik}^{\rm m}\bigr)}
  {\nu_{ki}^{\rm m}}
  +\frac{\nu_{ik}^{\rm m}}{\nu_{ki}^{\rm m}}\Delta\dot m_i
 \notag\\*
 \simeq{}&
  \mathcal D_{ik}^{(\phi)}\dot{\widetilde q}_k
  -\dot{\widetilde q}_i
  -\dot{\mathfrak d}_{ik}^{\rm R}
   \bigl(1-\dot{\widetilde q}_i\bigr).
 \label{eq:v3_rdot_right}
\end{align}
The approximation retains the clock-transfer and first-order pseudorange-rate
terms used in the processing model.  The corresponding PRN measurement is
\begin{equation}
  \operatorname{PRN}_{ij}
  =\mathfrak d_{ij}^{\rm R}
   -\bigl(\mathcal D_{ij}^{(\phi)}q_j-q_i\bigr)
   +N_{ij}^{\rm PRN}+B_{ij},
  \label{eq:v3_prn}
\end{equation}
where \(N_{ij}^{\rm PRN}\) is the ranging noise and \(B_{ij}\) is the constant
ranging bias, both in seconds. Combining a precise sideband rate with a PRN range is a sensor-fusion procedure~\cite{Reinhardt2024Ranging}. The integrated sideband comparison provides a range-like observable in seconds,
\begin{align}
 d_{ij}^{\rm sb}(u)&=K_{ij}\notag\\*
 &\quad{}-\int_0^u\Biggl[\frac{\dot s_{ij}^{\rm sb}-\dot s_{ij}^{\rm c}-(\nu_{ji}^{\rm m}-\nu_{ij}^{\rm m})}{\nu_{ji}^{\rm m}}\notag\\*
 &\quad{}-\mathcal D_{ij}^{(\phi)}\Delta\dot m_j\Biggr]\mathrm du',\\
 d_{ik}^{\rm sb}(u)&=K_{ik}\notag\\*
 &\quad{}-\int_0^u\Biggl[\frac{\dot s_{ik}^{\rm sb}-\dot s_{ik}^{\rm c}-(\nu_{ki}^{\rm m}-\nu_{ik}^{\rm m})}{\nu_{ki}^{\rm m}}\notag\\*
 &\quad{}+\frac{\nu_{ik}^{\rm m}}{\nu_{ki}^{\rm m}}\Delta\dot m_i\Biggr]\mathrm du'.
 \label{eq:integrated-sideband-range}
\end{align}
The integration constants $K_{ij}$ and $K_{ik}$ cannot be obtained from the rates alone. The sideband integrals and PRN measurements track the same propagation and relative-clock evolution, but their noise contents differ. PRN carries ranging readout noise and a constant bias without modulation-chain noise, whereas the sideband integral retains modulation noise through the transferred clock. The fusion uses the mean PRN level to determine the integration constant, while retaining the more precise sideband evolution.
The resulting estimator is
\begin{align}
 \widetilde{\mathfrak d}_{ij}^{\rm R}(u)
 &=\left\langle
     \operatorname{PRN}_{ij}(u)
     +\int_{0}^{u}\dot r_{ij}(u')\,\mathrm du'
   \right\rangle_{T}
  \notag\\*
 &\quad{}-\int_{0}^{u}\dot r_{ij}(u')\,\mathrm du'
 \notag\\*
 &\simeq
 \mathfrak d_{ij}^{\rm R}+B_{ij}
 -\bigl(\mathcal D_{ij}^{(\phi)}\widetilde q_j-\widetilde q_i\bigr).
 \label{eq:v3_prn_sideband_fusion}
\end{align}
Here \(\langle\cdot\rangle_T\) denotes the mean over the selected estimation
interval.  Equation~\eqref{eq:v3_prn_sideband_fusion} carries the bias \(B_{ij}\) into the reconstructed pseudorange.

\section{GW response and noise suppression}\label{sec:noise}
\subsection{Plus and cross polarization responses}
The GW calculation supplies the response of the six directed links to plus and cross polarizations. For the present preprocessing study, the temporal dependence is monochromatic, as appropriate to a short observation of a slowly evolving compact binary. The response is specified by a propagation direction, polarization basis, angular frequency, inclination, and amplitude normalization. It does not require a population model.

Let $\theta$ and $\phi$ be the polar and azimuthal angles of the source direction in the coordinates of the constellation, and let $\psi$ be the polarization angle. The propagation and polarization vectors used in the response are
\begin{align}
\boldsymbol e_k&=(-\sin\theta\cos\phi,-\sin\theta\sin\phi,-\cos\theta),\nonumber\\*
\boldsymbol e_p&=(\cos\psi\cos\theta\cos\phi+\sin\psi\sin\phi,
\notag\\*
 &\quad{}\cos\psi\cos\theta\sin\phi-\sin\psi\cos\phi,\notag\\*
 &\quad{}-\cos\psi\sin\theta),\nonumber\\*
\boldsymbol e_q&=(\sin\psi\cos\theta\cos\phi-\cos\psi\sin\phi,
\notag\\*
 &\quad{}\sin\psi\cos\theta\sin\phi+\cos\psi\cos\phi,\notag\\*
 &\quad{}-\sin\psi\sin\theta).
\label{eq:polarization-basis}
\end{align}
For each beam the instantaneous unit vector is $\boldsymbol n_{ij}=(\boldsymbol r_i-\boldsymbol r_j)/T_{ij}^{\rm g}$. Its projections on the two polarization tensors are
\begin{align}
 \xi_{ij}^+&=(\boldsymbol n_{ij}\!\cdot\boldsymbol e_p)^2-(\boldsymbol n_{ij}\!\cdot\boldsymbol e_q)^2,
 \notag\\*
 \xi_{ij}^\times&=2(\boldsymbol n_{ij}\!\cdot\boldsymbol e_p)(\boldsymbol n_{ij}\!\cdot\boldsymbol e_q),
 \quad i\ne j.
 \label{eq:polarization-projections}
\end{align}
The inclination $\iota$ sets the relative polarization amplitudes. The coefficients and phases retained in the response model are
\begin{align}
 a_+&=\tfrac12(1+\cos^2\iota)\cos2\psi,\notag\\*
  b_+&=\cos\iota\sin2\psi,\nonumber\\*
 a_\times&=-\tfrac12(1+\cos^2\iota)\sin2\psi,\notag\\*
 b_\times&=\cos\iota\cos2\psi,\nonumber\\*
 H_A&=\sqrt{a_A^2+b_A^2},\notag\\*
 \varphi_A&=\operatorname{atan2}(b_A,a_A),\quad A\in\{+,\times\}.
 \label{eq:polarization-amplitudes}
\end{align}
The quantities $H_A$ are dimensionless inclination and polarization factors. An overall strain amplitude is applied separately.

For example, the normalized fractional-frequency response on the link received by spacecraft 1 from spacecraft 2 is
\begin{align}
 g_{12}(t)={}&-\frac{1}{2(1-\boldsymbol n_{12}\!\cdot\boldsymbol e_k)}\Bigl\{
 \notag\\*
 &\quad{}H_+\xi_{12}^+\bigl[\cos\{\omega(t-\boldsymbol r_1\!\cdot\boldsymbol e_k)-\varphi_+\}
 \nonumber\\*[-0.3ex]
 &\quad{}-\cos\{\omega(t-\boldsymbol r_2\!\cdot\boldsymbol e_k-T_{12}^{\rm g})-\varphi_+\}\bigr]
 \nonumber\\*
 &-H_\times\xi_{12}^\times\bigl[\cos\{\omega(t-\boldsymbol r_1\!\cdot\boldsymbol e_k)-\varphi_\times\}
 \nonumber\\*[-0.3ex]
 &\quad{}-\cos\{\omega(t-\boldsymbol r_2\!\cdot\boldsymbol e_k-T_{12}^{\rm g})-\varphi_\times\}\bigr]\Bigr\}.
 \label{eq:link-gw-response}
\end{align}
Here $\varphi_+$ and $\varphi_\times$ are the phase offsets of the plus and cross polarization components. They are determined by $\varphi_A=\operatorname{atan2}(b_A,a_A)$ in Eq.~\eqref{eq:polarization-amplitudes}, combining the inclination and polarization coefficients into the amplitude--phase form used in the cosine terms. The source azimuth is denoted separately by $\phi$. The quantity $\omega=2\pi f_{\rm GW}$ is the angular frequency, $T_{12}^{\rm g}$ is in seconds, and $\boldsymbol r_i\!\cdot\boldsymbol e_k$ is the position-dependent time offset entering the wave phase. Reversing the link interchanges the spacecraft labels and changes the denominator to $1+\boldsymbol n_{12}\!\cdot\boldsymbol e_k$. Cyclic permutation supplies the other four responses. The instantaneous geometric separation is used in the wave phase. The phase readout contribution $h_{ij}^{(\phi)}$ and the frequency response $g_{ij}$ have different units. They are related by the same differentiation and normalization as the other optical phase terms.

The numerical simulation uses a single monochromatic source with $(f_{\rm GW},\iota,\psi,\theta,\phi)=(10^{-3}\,\mathrm{Hz},0^\circ,0^\circ,60^\circ,180^\circ)$. Its contribution to each science frequency channel is $A_{\rm GW}g_{ij}$ with a fixed dimensionless strain amplitude $A_{\rm GW}=10^{-19}$. This amplitude is held fixed in the comparison of TDI observables. The link response and the equivalent-strain normalization use the same source direction, inclination, and polarization. Positions are measured relative to the constellation centre, so this response model describes the constellation-relative wave phase over the two-day simulation.
\subsection{Instrumental-noise model}
The noise realization is constructed from Gaussian processes with prescribed one-sided amplitude spectral densities (ASDs). Independent processes represent the individual lasers, test masses, optical readouts, modulation chains, and ranging errors. Each spacecraft clock is shared by all measurements made with that clock. Spacecraft angular motion is likewise carried consistently into the two local optical assemblies. This reuse of physical fluctuations preserves correlations between the science and auxiliary channels that are needed for noise cancellation.

Let $\nu_0$ be the optical normalization frequency and let $C_{ij}=\dot p_{ij}/\nu_0$ be the fractional-frequency noise of laser $ij$, with $p_{ij}$ measured in cycles. We use the laser frequency-noise model of Ref.~\cite{Hartig2025TTLSignals} and the test-mass acceleration and optical-path displacement spectra of Ref.~\cite{Robson2019Sensitivity}. In fractional-frequency units, their one-sided ASDs are
\begin{align}
\sqrt{S_C(f)}&=\frac{s_\nu}{\nu_0}
 \sqrt{1+\left(\frac{2\,\mathrm{mHz}}{f_{\rm eff}}\right)^4},
 \notag\\* f_{\rm eff}&=\max(f,10^{-4}\,\mathrm{Hz}),\label{eq:laser-asd}\\
\sqrt{S_{y_{\rm acc}}(f)}&=\frac{s_a}{2\pi c_0 f}
 \sqrt{1+\left(\frac{0.4\,\mathrm{mHz}}{f}\right)^2}\notag\\*
 &\quad{}\times\sqrt{1+\left(\frac{f}{8\,\mathrm{mHz}}\right)^4},\label{eq:acc-asd}\\
\sqrt{S_{y_{\rm op}}(f)}&=\frac{2\pi f s_x}{c_0}
 \sqrt{1+\left(\frac{2\,\mathrm{mHz}}{f}\right)^4}.
 \label{eq:optical-asd}
\end{align}
Here $s_\nu$ is the high-frequency laser-frequency ASD in $\mathrm{Hz}/\sqrt{\mathrm{Hz}}$, $s_a$ is an acceleration ASD, and $s_x$ is an optical-path displacement ASD. The cutoff in $f_{\rm eff}$ regularizes the laser noise in the finite simulation record. We refer to the combined test-mass acceleration and optical-path noise as the secondary-noise floor. The optical-bench displacement spectrum uses a separate amplitude $s_{\Delta}$ and the same $2\,\mathrm{mHz}$ knee as the optical-path spectrum. In the numerical configuration, $s_{\Delta}=1.5\times10^{-8}\,\mathrm{m}/\sqrt{\mathrm{Hz}}$, corresponding to $10^3s_x$. This ratio specifies an injected optical-bench-motion level for testing its cancellation and is not an optical-path noise requirement.

The stochastic clock variable used in frequency data is $Q_i=(f_c/\nu_0)\dot q_i$, where $f_c$ is the clock reference frequency and $q_i$ is the time error in seconds. Similarly, $M_{ij}=(f_c/\nu_0)\dot m_{ij}$ represents modulation-chain noise in the same normalization. Their ASDs are
\begin{align}
 \sqrt{S_Q(f)}&=\frac{f_c}{\nu_0}s_q
 \left(\frac{f}{1\,\mathrm{Hz}}\right)^{-1/2},\notag\\*
 \sqrt{S_{M^{L,R}}(f)}&=\frac{f_c}{\nu_0}s_m^{L,R}
 \left(\frac{f}{1\,\mathrm{Hz}}\right)^{1/3}.
 \label{eq:clock-mod-asd}
\end{align}
The superscripts $L$ and $R$ distinguish the two local modulation-chain settings. They label hardware channels rather than independent spacecraft clocks. Pseudorange noise is white in time units with ASD $s_R$. Its constant bias is generated separately and is not part of the stationary spectrum.

For any of the small attitude angles $\vartheta$, define the normalized angular-rate template $\mathcal T_\vartheta=\dot\vartheta/c_0$. The angular spectra used for spacecraft motion, optical-assembly motion, and DWS readout have the form
\begin{equation}
 \sqrt{S_{\mathcal T_\vartheta}(f)}=\frac{2\pi f}{c_0}s_\vartheta
 \sqrt{1+\left(\frac{f_\vartheta}{f}\right)^4}.
 \label{eq:angular-asd}
\end{equation}
The amplitude $s_\vartheta$ is in radians per square root hertz. The knee frequencies are $0.8\,\mathrm{mHz}$ for spacecraft angular motion and optical-assembly yaw, $0.5\,\mathrm{mHz}$ for optical-assembly pitch, and $2\,\mathrm{mHz}$ for DWS readout~\cite{George2023TTL}. Multiplication of $\mathcal T_\vartheta$ by a TTL coefficient in metres per radian gives a dimensionless fractional-frequency contribution. Numerical amplitudes are specified in Table~\ref{tab:noise-settings}.

These spectra describe the noise model of the present simulation. Each process is generated at the internal sampling rate by Fourier shaping, with the zero-frequency and Nyquist bins set to zero, and then enters every appropriate measurement before common filtering and decimation. The numerical realization sets independent reference/backlink readout noise and independent science-sideband optical noise to zero. The phase equations retain these terms to identify where they would enter an extended model. This distinction is necessary when comparing a simulated cancellation with an instrument noise budget.
\subsection{Optical-bench noise reduction and the six inter-spacecraft observables}
\label{subsec:v3_xi_eta}

The test-mass/reference difference
\begin{equation}
  z_{ij}=\frac{\varepsilon_{ij}-\tau_{ij}}{2}
  =-\nu_{ik}\boldsymbol n_{ji}\!\cdot
    \bigl(\boldsymbol\delta_{ij}-\boldsymbol\Delta_{ij}\bigr)
  \label{eq:v3_z_testmass}
\end{equation}
contains the local test-mass-to-bench motion.  The optical-bench-corrected one-way
observable is written here as \(\zeta_{ij}\).
\begin{equation}
  \zeta_{ij}
  =s_{ij}^{\rm c}
   -\frac{\nu_{ji}}{\nu_{ik}}z_{ij}
   -\frac{\nu_{ji}}{\nu_{jk}}\mathcal D_{ij}^{(\phi)}z_{ji}.
  \label{eq:v3_zeta}
\end{equation}
The symbol \(\zeta_{ij}\) distinguishes this data stream from the clock-coupling
coefficient introduced below.  The two arm orientations are then reduced to
\begin{align}
 \eta_{ij}^{\rm obs}
 &=\zeta_{ij}
   -\mathcal D_{ij}^{(\phi)}\frac{\tau_{jk}-\tau_{ji}}{2},
 \label{eq:v3_eta_left}\\
 \eta_{ik}^{\rm obs}
 &=\zeta_{ik}+\frac{\tau_{ij}-\tau_{ik}}{2}.
 \label{eq:v3_eta_right}
\end{align}
The superscript ``obs'' emphasizes that these are full observables. Besides
laser phase, they retain GW response and the secondary noises
present in the constituent measurements.  A laser-only algebraic reduction of
the same equations may be denoted \(\eta_{ij}^{(p)}\), but it is not substituted
for \(\eta_{ij}^{\rm obs}\) in numerical data products.

After optical-bench reduction, the local clock correction gives
\begin{equation}
 \eta_{ij}^{(\phi,0)}=\eta_{ij}^{\rm obs}-b_{jk}r_{ij},
 \qquad \eta_{ik}^{(\phi,0)}=\eta_{ik}^{\rm obs}.
 \label{eq:v3_eta_phase_local_clock}
\end{equation}
In reduced single-spacecraft laser notation, with backlink noise neglected in the numerical realization, these locally corrected observables have the form
\begin{align}
 \eta_{ij}^{(\phi,0)}
 ={}&h_{ij}^{(\phi)}
 +\mathcal D_{ij}^{(\phi)}p_j-p_i
 -(a_{ij}-b_{jk})\widetilde q_i
 \notag\\*
 &{}+\nu_{ji}\!\left[
   \mathcal D_{ij}^{(\phi)}
   \bigl(\boldsymbol n_{ij}\!\cdot\!\boldsymbol\delta_{ji}\bigr)
   +\boldsymbol n_{ji}\!\cdot\!\boldsymbol\delta_{ij}
 \right]
 +N_{ij}^{\rm opt}
 \notag\\*
 &-\left[
   b_{jk}\mathcal D_{ij}^{(\phi)}m_j-a_{ij}m_i
 \right]
 \notag\\*
 &\quad{}+\int^{u}\!\left[
   a_{ij}-(1-\dot{\mathfrak d}_{ij}^{\rm R})b_{jk}
 \right]\mathrm du',
 \label{eq:v3_eta_left_expanded}\\
 \eta_{ik}^{(\phi,0)}
 ={}&h_{ik}^{(\phi)}
 +\mathcal D_{ik}^{(\phi)}p_k-p_i
 -(b_{ij}+a_{ik})\widetilde q_i
 \notag\\*
 &{}+\nu_{ki}\!\left[
   \mathcal D_{ik}^{(\phi)}
   \bigl(\boldsymbol n_{ik}\!\cdot\!\boldsymbol\delta_{ki}\bigr)
   +\boldsymbol n_{ki}\!\cdot\!\boldsymbol\delta_{ik}
 \right]
 +N_{ik}^{\rm opt}
 \notag\\*
 &+(b_{ij}+a_{ik})m_i
 \notag\\*
 &\quad{}+\int^{u}\!\left[
   a_{ik}+(1-\dot{\mathfrak d}_{ik}^{\rm R})b_{ij}
 \right]\mathrm du'.
 \label{eq:v3_eta_right_expanded}
\end{align}
Here \(p_i=p_{ij}\) is the laser phase retained in the cyclic orientation \((i,j,k)=(1,2,3),(2,3,1),(3,1,2)\), and \(m_i=\widetilde q_i-q_i=(\nu_{ij}^{\rm m}/\nu_{ik}^{\rm m})m_{ij}\) is the effective local modulation timing noise.  These expanded equations expose the GW, laser, test-mass,
optical-readout, clock, and modulation terms. Equations~\eqref{eq:v3_eta_left} and
\eqref{eq:v3_eta_right} remain the definitions used to form the data streams.

\subsection{Laser-noise suppression with geometric TDI}
The intermediate observables retain instrumental fluctuations, including laser, clock, test-mass, optical-path, modulation, and TTL noise. Their subsequent suppression follows the physical information carried by each channel. TDI first suppresses laser noise by comparing two synthesized optical paths. Sideband clock transfer then supplies the additional information required for clock calibration. Angular readouts are used separately to estimate TTL coupling.

In the laser-only part of the reduced phase observable, a directed link has the form $\mathcal D_{ij}^{(\phi)}p_j-p_i$. Consecutive links therefore cancel the intermediate laser phases when their delays are ordered along a path. Denote the two path operators by $\mathcal P$ and $\mathcal P'$, with common reference spacecraft $i_0$. Their difference leaves
\begin{equation}
 X_p=(\mathcal P-\mathcal P')p_{i_0}.
 \label{eq:laser-path-cancellation}
\end{equation}
Matching the two accumulated light times to the required order suppresses this residual. The algebraic formulation imposes cancellation on polynomials in delay operators, while the geometric formulation selects paths with the corresponding event closure~\cite{Dhurandhar2002Algebraic,Vallisneri2005Geometric,Wang2022Geometric}. Neither approach permits arbitrary reordering of time-dependent delays. For frequency data, the same paths use the Doppler-weighted operators of Eq.~\eqref{eq:v3_frequency_delay}.

The preprocessing algorithm applies to all geometric TDI combinations. For a given combination, the ordered sequence of directed links and the sense of traversal specify the delays and advances along each synthesized path. The same sequence determines how to transport the science measurements, clock-transfer observables and angular templates. Relabelling the spacecraft generates the corresponding cyclic permutations and exchanges~\cite{Wang2022Geometric,Wang2023Sensitivity}.

\begin{figure}[!tbp]
\centering
\includegraphics[width=.90\linewidth]{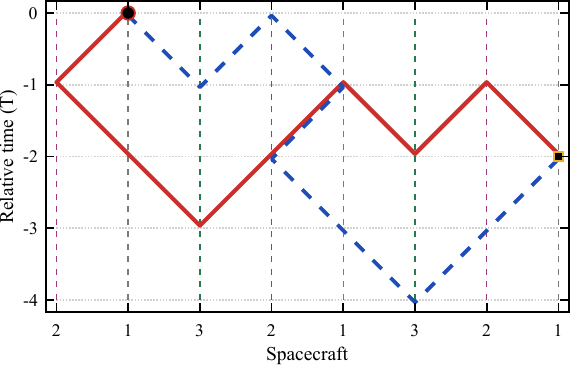}
\caption{Two synthesized optical paths of the modified second-generation Beacon-type combination $[P]_{2}^{16}$. Each path contains eight one-way measurements. The spacecraft labels and relative propagation times are obtained from the ordered path representation. The two paths share their reference and endpoint events to the order of the \mbox{geometric construction}}
\label{fig:tdi-path}
\end{figure}

In the usual $n$-link nomenclature, $n$ counts the one-way measurement terms in both synthesized paths combined. Each use of the same directed optical link at a different epoch contributes a separate term. For example, the two branches of the Beacon-type combination $[P]_{2}^{16}$ in Fig.~\ref{fig:tdi-path} each contribute eight terms. The superscript 16 gives the total number of terms, and the subscript 2 identifies the member of the Beacon family~\cite{Wang2023Sensitivity}.

With $D_{ij}=\mathcal D_{ij}^{(\phi)}$ and $\eta_{ij}=\eta_{ij}^{\rm obs}$, the ordered transports for the two branches in Fig.~\ref{fig:tdi-path} are
\begin{equation}
\begin{aligned}
 A&=(D_{12},D_{21},D_{13},D_{23}^{-1},D_{12}^{-1},D_{13},D_{23}^{-1},D_{21}),\\
 B&=(D_{13},D_{23}^{-1},D_{21},D_{12},D_{21},D_{13},D_{23}^{-1},D_{12}^{-1}).
\end{aligned}
\label{eq:beacon-path-words}
\end{equation}
A delay $D_{ij}$ takes the receiving event to the earlier emitting event. The inverse transport contributes the signed observable $-D_{ij}^{-1}\eta_{ij}$. The corresponding sixteen-term phase combination is
\begin{equation}
 [P]_{2}^{16}=\mathcal A-\mathcal B,
 \label{eq:beacon-explicit}
\end{equation}
with the branch sums
\begin{align}
 \mathcal A={}&\eta_{12}\nonumber\\*
 &+D_{12}\eta_{21}\nonumber\\*
 &+D_{12}D_{21}\eta_{13}\nonumber\\*
 &-D_{12}D_{21}D_{13}D_{23}^{-1}\eta_{23}\nonumber\\*
 &-D_{12}D_{21}D_{13}D_{23}^{-1}D_{12}^{-1}\eta_{12}\nonumber\\*
 &+D_{12}D_{21}D_{13}D_{23}^{-1}D_{12}^{-1}\eta_{13}\nonumber\\*
 &-D_{12}D_{21}D_{13}D_{23}^{-1}D_{12}^{-1}D_{13}D_{23}^{-1}\eta_{23}\nonumber\\*
 &+D_{12}D_{21}D_{13}D_{23}^{-1}D_{12}^{-1}D_{13}D_{23}^{-1}\eta_{21}.
 \label{eq:beacon-branch-a}
\end{align}
\begin{align}
 \mathcal B={}&\eta_{13}\nonumber\\*
 &-D_{13}D_{23}^{-1}\eta_{23}\nonumber\\*
 &+D_{13}D_{23}^{-1}\eta_{21}\nonumber\\*
 &+D_{13}D_{23}^{-1}D_{21}\eta_{12}\nonumber\\*
 &+D_{13}D_{23}^{-1}D_{21}D_{12}\eta_{21}\nonumber\\*
 &+D_{13}D_{23}^{-1}D_{21}D_{12}D_{21}\eta_{13}\nonumber\\*
 &-D_{13}D_{23}^{-1}D_{21}D_{12}D_{21}D_{13}D_{23}^{-1}\eta_{23}\nonumber\\*
 &-D_{13}D_{23}^{-1}D_{21}D_{12}D_{21}D_{13}D_{23}^{-1}D_{12}^{-1}\eta_{12}.
 \label{eq:beacon-branch-b}
\end{align}
Every operator product is kept in the written order, with its rightmost operator acting first. The frequency observable uses the same transport sequences and the Doppler-weighted operators $\mathcal D^{(f)}$. Its clock-calibrated form follows by applying the relay correction below to these branches. This expression and the space-time trajectory therefore specify the same Beacon-type observable~\cite{Wang2023Sensitivity}.

The sideband clock differences can be propagated along the same path structure. This makes their relay algebra parallel to the telescoping laser terms, while their coupling coefficients must also be retained. A geometric construction of such clock subtraction for arbitrary two-path observables is developed in Ref.~\cite{Luo2026GeometricClock}.

\subsection{Clock relay along a geometric TDI path}
\label{subsec:v3_clock_relay}

For the relay algebra, let \(r_{ij}\) denote the clock-difference contribution
\(\mathcal D_{ij}^{(\phi)}q_j-q_i\), in seconds, carried by the sideband
observable. The following identities isolate this clock contribution. When
the measured sideband data are used for calibration, the remaining modulation
and readout noises propagate through the same operations.
An index preceded by a minus sign denotes inverse-delay transport, with \(\mathcal D_{-ij}^{(\phi)}=(\mathcal D_{ji}^{(\phi)})^{-1}\).  It does not
denote a negative spacecraft number or an additional physical clock.  In
particular, the path-dependent bookkeeping value \(q_{-i}\) is defined by inverse transport
\(q_{-i}\equiv\mathcal D_{-ij}^{(\phi)}q_j\), so that
\begin{equation}
 r_{-ij}
 =\mathcal D_{-ij}^{(\phi)}q_j-q_{-i}=0.
 \label{eq:v3_relay_inverse_definition}
\end{equation}
If \(l\) is the intermediate spacecraft selected by an oriented path, the
clock-difference relay obeys
\begin{align}
 r_{i,-j}
 &=\mathcal D_{ij}^{(\phi)}q_{-j}-q_i
   =-\mathcal D_{ij}^{(\phi)}
      \mathcal D_{-jl}^{(\phi)}r_{lj}+r_{ij},
 \label{eq:v3_relay_forward_inverse}\\
 r_{-i,-j}
 &=\mathcal D_{-ij}^{(\phi)}q_{-j}-q_{-i}
   =-\mathcal D_{-ij}^{(\phi)}
      \mathcal D_{-jl}^{(\phi)}r_{lj}.
 \label{eq:v3_relay_inverse_inverse}
\end{align}
Equations~\eqref{eq:v3_relay_forward_inverse} and
\eqref{eq:v3_relay_inverse_inverse} express every transported clock difference
in terms of measured \(r\) observables.

For normalized-frequency processing, define
\begin{equation}
 \eta_{\ell}^{(f)}
 =\frac{1}{\nu_0}\frac{\mathrm d\eta_{\ell}^{\rm obs}}{\mathrm du},
 \qquad
 r_{\ell}^{(f)}
 =\lambda\frac{\mathrm dr_{\ell}}{\mathrm du},
 \qquad
 \lambda=\frac{f_{\rm c}}{\nu_0},
 \label{eq:v3_eta_r_frequency}
\end{equation}
where \(f_{\rm c}\) is the clock carrier and \(\ell\) labels an oriented link.
The numerical clock correction separates the nominal beat coefficient from the link Doppler term. Let $a_\ell^{(0)}$ denote the carrier beat coefficient before this term is included, so that $a_\ell=a_\ell^{(0)}-V_\ell\nu_{\rm remote}$, where $a_\ell$ is the full coefficient defined in Eq.~\eqref{eq:v3_beat_carrier_ref}. The normalized nominal carrier and reference-interferometer coefficients are
\begin{equation}
 \alpha_{\ell}^{(0)}=\frac{a_{\ell}^{(0)}}{f_{\rm c}},
 \qquad
 \beta_{\ell}=\frac{b_{\ell}}{f_{\rm c}}.
 \label{eq:v3_normalized_beat_coefficients}
\end{equation}
For the three link orientations that retain a local reference-interferometer
clock term, set
\begin{equation}
 \eta_{\ell}^{(f,0)}
 =\eta_{\ell}^{(f)}-\beta_{\ell}^{\star}r_{\ell}^{(f)};
 \label{eq:v3_eta_local_clock}
\end{equation}
for the opposite orientations,
\(\eta_{\ell}^{(f,0)}=\eta_{\ell}^{(f)}\).
The cyclic mapping is $\beta_{ij}^{\star}=b_{jk}/f_c$ and $\beta_{ik}^{\star}=-b_{ij}/f_c$. The local subtraction in Eq.~\eqref{eq:v3_eta_local_clock} acts on the $ij$ orientation, while both mapped coefficients enter the path clock correction below. The beat-frequency coefficients are held constant at their nominal values in this step. The remaining link clock coefficient is
\begin{equation}
 \kappa_{\ell}
 =\alpha_{\ell}^{(0)}-\beta_{\ell}^{\star}
  -\frac{V_{\ell}}{\lambda},
 \qquad
 V_{\ell}=\dot{\mathfrak d}_{\ell}^{\rm R}.
 \label{eq:v3_kappa_clock_coefficient}
\end{equation}
Here the numerical equal-carrier approximation $\nu_{\rm remote}\simeq\nu_0$ gives $V_\ell\nu_{\rm remote}/f_c\simeq V_\ell/\lambda$. The Doppler contribution is therefore included once, through the last term of Eq.~\eqref{eq:v3_kappa_clock_coefficient}.

Let \((i_0,i_1,\ldots,i_n)\) and
\((i'_0,i'_1,\ldots,i'_n)\) denote the two interfering geometric paths, with
the sign on each index pair specifying a forward or inverse link.  Define the
ordered frequency-delay products
\begin{equation}
 {\cal D}_{k}
 =\prod_{s=1}^{k-1}
  \mathcal D_{\pm i_{s-1}i_s}^{(f)},
 \qquad
 {\cal D}'_{k}
 =\prod_{s=1}^{k-1}
  \mathcal D_{\pm i'_{s-1}i'_s}^{(f)},
 \label{eq:v3_path_delay_products}
\end{equation}
where an empty product is the identity and the products retain the written path order. All Jacobians inside these products are evaluated at their own nested delayed or advanced epochs. A negatively oriented observable includes its orientation sign and inverse transport.  The clock-corrected geometric TDI observable is
\begin{align}
 X_{\rm clk}^{(f)}
 =\sum_{k=1}^{n}\Bigg\{&
 {\cal D}_{k}\eta_{\pm i_{k-1}i_k}^{(f,0)}
 \notag\\*
 &\quad{}+\kappa_{\pm i_{k-1}i_k}
  \sum_{m=1}^{k-1}{\cal D}_{m}
  r_{\pm i_{m-1}\,\pm i_m}^{(f)}
 \notag\\*
 &-{\cal D}'_{k}\eta_{\pm i'_{k-1}i'_k}^{(f,0)}
 \notag\\*
 &\quad{}-\kappa_{\pm i'_{k-1}i'_k}
  \sum_{m=1}^{k-1}{\cal D}'_{m}
  r_{\pm i'_{m-1}\,\pm i'_m}^{(f)}
 \Bigg\}.
 \label{eq:v3_clock_corrected_tdi}
\end{align}
In the slowly varying coefficient approximation used here, cancellation of the common clock term requires
\begin{equation}
 \sum_{k=1}^{n}
 \left(
  \kappa_{\pm i_{k-1}i_k}
  -\kappa_{\pm i'_{k-1}i'_k}
 \right)=0,
 \label{eq:v3_clock_closure}
\end{equation}
Here the \(\kappa\) coefficients, including their pseudorange-rate terms, are evaluated at the common output epoch, whereas the data and Doppler factors retain the nested propagation epochs. This closure criterion is therefore stated within the adopted slowly varying coefficient approximation, rather than as an identity for arbitrary time-dependent coefficients. No commutation of delay operators is used. Clock-transfer calibration and asynchronous TDI are discussed in Refs.~\cite{Wang2021Clock,Hartwig2022Unsynchronized}.

\subsection{DWS-based TTL model and coefficient estimation}
\label{subsec:v3_ttl_dws}

Let $\vartheta^{\rm P}$, $\vartheta^{\rm Y}$ and $\vartheta^{\rm R}$ denote small attitude rotations in radians. In a local frame with $x$ along the beam, pitch (P), yaw (Y) and roll (R) are rotations about $y$, $z$ and $x$, respectively. We use the linear angular TTL model of Refs.~\cite{Paczkowski2022TTL,Wanner2024TTLModel,Hartig2025TTLSignals}. A moving optical subassembly (MOSA) on bench $b$ contributes a local receive displacement and a transmit displacement observed at the distant spacecraft,
\begin{align}
 x_b^{\rm Rx}&=\Gamma_{b,\rm Y}^{\rm Rx}\vartheta_b^{\rm Y}+\Gamma_{b,\rm P}^{\rm Rx}\vartheta_b^{\rm P},\label{eq:ttl-rx}\\
 x_b^{\rm Tx}&=\Gamma_{b,\rm Y}^{\rm Tx}\vartheta_b^{\rm Y}+\Gamma_{b,\rm P}^{\rm Tx}\vartheta_b^{\rm P}.\label{eq:ttl-rx-tx}
\end{align}
In Eqs.~\eqref{eq:ttl-rx} and \eqref{eq:ttl-rx-tx}, $x_b^{\rm Rx,Tx}$ is in metres and $\Gamma_{b,s}^{\rm Rx,Tx}$ is the signed displacement per radian about axis $s\in\{\mathrm{Y},\mathrm{P}\}$. Differential wavefront sensing measures $\widehat\vartheta_b^s=\vartheta_b^s+n_b^s$, where $n_b^s$ is the angular readout noise. The displacement template for path $a$ is therefore
\begin{equation}
 \widehat x_b^a=\Gamma_{b,\rm Y}^a\widehat\vartheta_b^{\rm Y}+\Gamma_{b,\rm P}^a\widehat\vartheta_b^{\rm P},
 \qquad a\in\{{\rm Rx},{\rm Tx}\}.
 \label{eq:ttl-dws-template}
\end{equation}
The simulated physical displacement uses $\vartheta_b^s$, and the subtraction uses its DWS estimate $\widehat\vartheta_b^s$.

\begin{figure}[!tbp]
\centering\includegraphics[width=.99\linewidth]{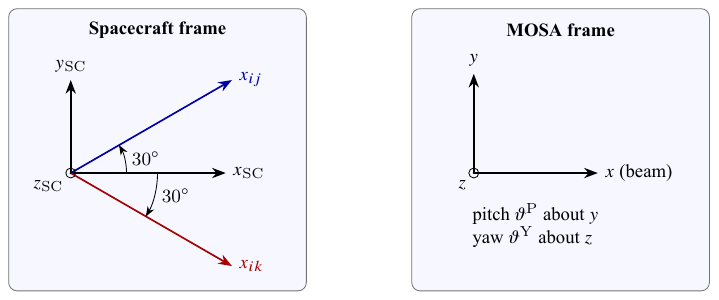}
\caption{Spacecraft and MOSA reference frames used in the angular model. The two beam axes are separated by $60^\circ$, and each is rotated by $30^\circ$ from the spacecraft bisector. Pitch and yaw are defined about the local transverse axes. The circle with a central dot indicates an axis directed out of the page}
\label{fig:frames}
\end{figure}

The frame transformation in Fig.~\ref{fig:frames} gives the DWS angles on the two benches of spacecraft $i$,
\begin{align}
 \widehat\vartheta_{ij}^{\rm Y}&=\vartheta_{{\rm SC},i}^{\rm Y}+\vartheta_{{\rm M},ij}^{\rm Y}+n_{ij}^{\rm Y},\notag\\*
 \widehat\vartheta_{ik}^{\rm Y}&=\vartheta_{{\rm SC},i}^{\rm Y}+\vartheta_{{\rm M},ik}^{\rm Y}+n_{ik}^{\rm Y},\label{eq:v3_dws_yaw}
\end{align}
\begin{align}
 \widehat\vartheta_{ij}^{\rm P}&=\vartheta_{{\rm SC},i}^{\rm P}\cos30^\circ-\vartheta_{{\rm SC},i}^{\rm R}\sin30^\circ+\vartheta_{{\rm M},ij}^{\rm P}+n_{ij}^{\rm P},\nonumber\\*
 \widehat\vartheta_{ik}^{\rm P}&=\vartheta_{{\rm SC},i}^{\rm P}\cos30^\circ+\vartheta_{{\rm SC},i}^{\rm R}\sin30^\circ+\vartheta_{{\rm M},ik}^{\rm P}+n_{ik}^{\rm P}.\label{eq:v3_dws_pitch}
\end{align}
The $x_{ij}$ and $x_{ik}$ axes point from spacecraft $i$ towards $j$ and $k$, at $+30^\circ$ and $-30^\circ$ from the bisector in Fig.~\ref{fig:frames}. The subscripts SC and M identify spacecraft attitude and MOSA motion relative to the spacecraft. Spacecraft roll projects with opposite signs onto the two pitch readouts.

The TTL displacement in the science measurement received at $i$ from $j$ is
\begin{align}
 x_{ij}^{\rm TTL}={}&
 \Gamma_{ij,\rm P}^{\rm Rx}\vartheta_{ij}^{\rm P}
 +\Gamma_{ji,\rm P}^{\rm Tx}\mathcal D_{ij}^{(\phi)}\vartheta_{ji}^{\rm P}\nonumber\\*
 &+\Gamma_{ij,\rm Y}^{\rm Rx}\vartheta_{ij}^{\rm Y}
 +\Gamma_{ji,\rm Y}^{\rm Tx}\mathcal D_{ij}^{(\phi)}\vartheta_{ji}^{\rm Y}.
 \label{eq:v3_ttl_link_phase}
\end{align}
Each coefficient carries the index of its physical bench. The receive term uses the angle measured locally on spacecraft $i$, and the transmit term uses the delayed angle on the bench of spacecraft $j$ facing $i$.
The reduced readout equations above displayed the longitudinal terms separately. Including TTL adds $\eta_{ij,\rm TTL}^{(\phi)}=(\nu_{ji}/c_0)x_{ij}^{\rm TTL}$ in the phase convention measured in cycles. If phase is instead expressed in radians, the conversion is $2\pi\nu_{ji}/c_0$. Thus the complete frequency stream is
\begin{equation}
 \eta_{ij,\rm total}^{(f)}=\eta_{ij,\rm longitudinal}^{(f)}
 +\frac{1}{\nu_0}\frac{\mathrm d}{\mathrm du}
       \left(\frac{\nu_{ji}}{c_0}x_{ij}^{\rm TTL}\right).
 \label{eq:ttl-full-stream}
\end{equation}
The same convention applies to the opposite local orientation. Transmit terms are delayed from the remote MOSA, whereas receive terms use the local angle. In the nominal equal-carrier normalization used numerically, the angular frequency templates are
\begin{equation}
 \mathcal T_s=\frac{1}{c_0}\frac{\mathrm d\widehat\vartheta^{s}}{\mathrm dt},
 \qquad s\in\{\mathrm{Y},\mathrm{P}\}.
 \label{eq:v3_dws_frequency_template}
\end{equation}
Each receive or transmit template is propagated through the selected TDI path with the same frequency-delay operators as the science data. The resulting columns describe the response to unit coupling coefficients, so their fitted linear combination directly predicts the TTL contamination in that observable~\cite{Paczkowski2022TTL,Wanner2024TTLModel}.
Let \({\bf y}(f)\) be the clock-corrected TDI data in the fitting band and let
\(\mathsf G(f)\) contain the corresponding TDI-propagated receive/transmit,
yaw/pitch templates.  Before the discrete Fourier transform, both are multiplied
by the same cosine window
\begin{equation}
 w_{\rm fit}(t_n)=1-\cos\!\left[
   \frac{2\pi(t_n+\Delta t_{\rm d}/2)}{T_{\rm fit}}
 \right],
 \;
 \Delta t_{\rm d}=\frac{1}{f_{\rm d}},
 \label{eq:v3_ttl_window}
\end{equation}
where \(T_{\rm fit}\) is the analyzed duration.  The fit is performed over the
\(0.01\)--\(0.98\,{\rm Hz}\) band.  Real and imaginary parts are stacked before
regression.
\begin{equation}
 {\bf y}_{\mathbb R}
 =\begin{bmatrix}\operatorname{Re}{\bf y}\\
                  \operatorname{Im}{\bf y}\end{bmatrix},
 \qquad
 \mathsf G_{\mathbb R}
 =\begin{bmatrix}\operatorname{Re}\mathsf G\\
                  \operatorname{Im}\mathsf G\end{bmatrix}.
 \label{eq:v3_ttl_real_stack}
\end{equation}
The real coupling coefficients minimize the weighted least-squares objective $\|\boldsymbol W^{1/2}(\boldsymbol y_{\mathbb R}-\mathsf G_{\mathbb R}\boldsymbol\Gamma)\|^2$. The solution and fitted spectral residual are
\begin{equation}
 \widehat{\boldsymbol\Gamma}
 =\left(\mathsf G_{\mathbb R}^{\mathsf T}{\bf W}
              \mathsf G_{\mathbb R}\right)^{-1}
    \mathsf G_{\mathbb R}^{\mathsf T}{\bf W}{\bf y}_{\mathbb R},
 \qquad
 {\bf y}_{\rm cal}
 ={\bf y}_{\mathbb R}-\mathsf G_{\mathbb R}\widehat{\boldsymbol\Gamma}.
 \label{eq:v3_ttl_least_squares}
\end{equation}
For the unweighted fit, \({\bf W}={\bf I}\).  For the shot-noise-normalized fit,
each row of \({\bf y}_{\mathbb R}\) and \(\mathsf G_{\mathbb R}\) is divided by
the corresponding shot-noise amplitude \(n_{\rm shot}(f)\), which is
equivalent to diagonal weights
\begin{equation}
 W_{ff}=\frac{1}{n_{\rm shot}^{2}(f)}.
 \label{eq:v3_ttl_weights}
\end{equation}
The weights are repeated for real and imaginary rows. Here \(n_{\rm shot}(f)=2\pi f s_x/c_0\), where \(s_x\) is the optical-path noise level. The fitted coefficients are also applied to the time-domain templates to produce the calibrated time series. Columns that have the same propagated delay signature are exactly degenerate
and are merged before Eq.~\eqref{eq:v3_ttl_least_squares}. The fit therefore returns identifiable linear combinations of their coupling coefficients.

This procedure estimates the coefficients from the clock-calibrated data and propagates the fitted angular contribution back to the time domain for subtraction. It does not use the injected coefficients. DWS noise makes the template matrix noisy, so ordinary weighted least squares need not remain unbiased as angular readout noise increases. Complementary approaches include the marginalized-likelihood estimator of Ref.~\cite{Chen2025TTL} and the convolutional-neural-network method developed for high DWS noise in Ref.~\cite{Chen2026CNN}. These methods provide alternatives to the least-squares implementation considered here.

\subsection{Filtering, decimation, and delay--filter consistency}
\label{subsec:v3_sampling_filter}

The orbit and noise fields are synthesized on a high-rate coordinate-time grid,
whereas every measurement retains its local affine-clock tag \(\tau_i\).
Filtering is applied to each locally tagged measurement sequence before
decimation, preserving the asynchronous clock coordinates.  For a finite-impulse-response low-pass filter
of order \(2N_{\rm F}\), let
\(\alpha_k\) be its coefficients and \(\Delta t=1/f_{\rm s}\) the physical
sampling interval. The discrete convolution and corresponding filter transfer function are written in the form used in onboard-processing studies~\cite{Bayle2019Filters,Staab2024Onboard}
\begin{align}
 (\mathcal F x)[n]
 &=\sum_{k=0}^{2N_{\rm F}}\alpha_k x[n-k],
 \label{eq:v3_fir_discrete}\\
 H_{\rm F}(f)
 &=\sum_{k=0}^{2N_{\rm F}}\alpha_k
   \exp\!\left({\mathrm i\,2\pi f k\Delta t}\right),
 \label{eq:v3_fir_transfer}
\end{align}
where the sign of the exponential follows the Fourier-transform convention
used for the data.  If \(M=f_{\rm s}/f_{\rm d}\) is the integer ratio between
the physical and output sample rates, decimation is
\begin{equation}
 y[m]
 =(\mathcal S_M\mathcal F x)[m]
 =\sum_{k=0}^{2N_{\rm F}}\alpha_k x[mM-k],
 \label{eq:v3_filter_decimate}
\end{equation}
where \(f_{\rm d}\) is the decimated sample rate.  The first \(2N_{\rm F}\)
filtered samples are removed before down-sampling so that the filter transient
does not affect the retained science data.

Fractional propagation times generally do not coincide with the output sample grid. Write a requested delay as $d f_{\rm d}=N_{\rm d}+\delta$, where $N_{\rm d}$ is the integer sample shift and $0\leq\delta<1$. A local Lagrange interpolator evaluates the shifted sequence using
\begin{align}
 x[n-N_{\rm d}-\delta]&\simeq\sum_{k\in\mathcal K}h_k(\delta)x[n-N_{\rm d}-k],\notag\\*
 h_k(\delta)&=\prod_{\substack{j\in\mathcal K\\j\ne k}}\frac{\delta-j}{k-j}.
 \label{eq:lagrange-interpolation}
\end{align}
Here $\mathcal K$ is the set of interpolation-node offsets around the required epoch. The example uses 20 nodes. The coefficients are recalculated for the fractional part of each time-dependent delay. Integer sample shifts, fractional interpolation, and the Doppler Jacobian are distinct operations in the frequency-delay operator. The inverse-delay path uses the corresponding advanced epoch, with samples outside the available interval excluded.

Filtering before decimation is required because spectral power above the new Nyquist frequency folds into the retained band. It cannot be removed afterward by increasing the interpolation order. Likewise, interpolation error and delay--filter noncommutation are different residual mechanisms. They must be evaluated with the actual filter and interpolation response, rather than absorbed into an assumed white noise floor~\cite{Shaddock2004Postprocessed,Bayle2019Filters,Staab2024Onboard}.

A time-varying delay and a fixed filter do not commute exactly~\cite{Bayle2019Filters,Staab2024Onboard}.  For a phase
fluctuation \(x\), let \(\nu_x=\mathrm dx/\mathrm dt\) be its associated
frequency fluctuation.  The leading residual power spectral density is
\begin{equation}
 S_{[\mathcal F,\mathcal D]x}(f)
 \simeq
 \dot{\mathfrak d}^{\,2}
 \left|
   \frac{1}{2\pi}\frac{\mathrm dH_{\rm F}(f)}{\mathrm df}
 \right|^{2}
 S_{\nu}(f),
 \label{eq:v3_filter_delay_commutator}
\end{equation}
where \(\dot{\mathfrak d}\) is the slowly varying link pseudorange rate and
\(S_{\nu}=S_{\nu_x}\) is the power spectral density of the time derivative of
the phase \(x\).  Equation~\eqref{eq:v3_filter_delay_commutator} is therefore a
phase-domain commutator budget.  Frequency-readout streams are obtained through
Eq.~\eqref{eq:v3_phase_to_frequency}.  Primitive measurements are filtered
and decimated consistently before constructing \(\eta^{\rm obs}\) and the
geometric TDI observable at the output epochs.

The time series used for the stage comparison are mean-centred before the TTL fit. A separate option for removing slow trends is the quadratic projection. For sample
number \(n\), define
\begin{align}
 {\bf X}_{n}&=(1,n,n^{2}),\notag\\*
 \widehat{\boldsymbol a}
 &=({\bf X}^{\mathsf T}{\bf X})^{-1}{\bf X}^{\mathsf T}{\bf y},
 \notag\\*
 {\bf y}_{\rm d}&={\bf y}-{\bf X}\widehat{\boldsymbol a},
 \label{eq:v3_quadratic_detrend}
\end{align}
where \({\bf y}\) is a sampled TDI stream and \({\bf y}_{\rm d}\) is the
detrended stream.

\section{Numerical simulation with the LISA constellation}\label{sec:results}
\subsection{Simulation configuration and processing flow}
\label{subsec:configuration}
\begin{figure*}[!tbp]
\centering\includegraphics[width=\linewidth]{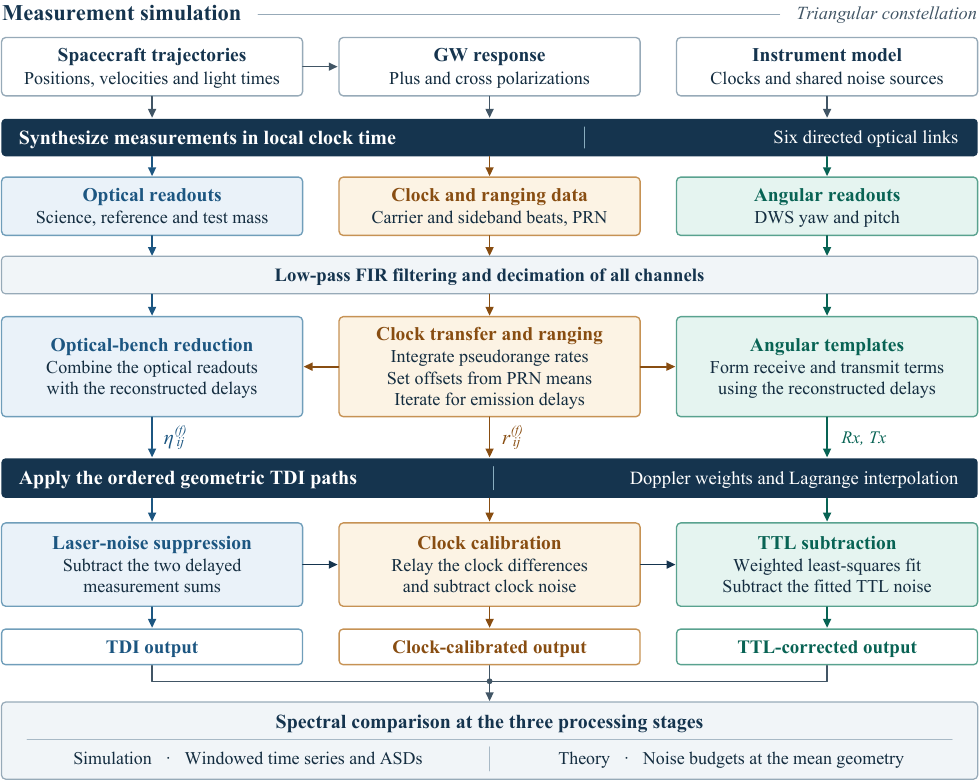}
\caption{Simulation and preprocessing in TriPre-GW. Reconstructed light travel times enter both the science and angular channels. The same ordered TDI paths act on all three data streams. The TTL fit uses the clock-calibrated data and the propagated angular templates. The three outputs correspond to the spectra in Fig.~\ref{fig:tdi}(b)}
\label{fig:flow}
\end{figure*}

Figure~\ref{fig:flow} shows how TriPre-GW constructs a calibrated TDI observable from simulated measurements. Spacecraft trajectories determine the light travel times and the response of each directed link to the two GW polarizations. We express the measurements in local clock time and use the same realization of each physical fluctuation in every channel to which it contributes. All channels undergo the same filtering and decimation.

Carrier and sideband measurements supply the clock-transfer observables and the pseudorange rates. Integrating these rates and fixing the integration constants with the PRN measurements gives the reception delays. We then determine the emission delays iteratively. The reconstructed delays enter both the optical-bench reduction and the construction of the receive and transmit angular templates. The chosen geometric paths specify the ordered time shifts for the science, clock and angular data. We retain the TDI output before clock calibration, the clock-calibrated output and the residual after TTL subtraction. The analytical spectra use the same paths and the mean constellation geometry.

All numerical figures use the LISA constellation. For this example, we set the observation time to two days. Measurements are synthesized at $20\,\mathrm{Hz}$, passed through a common 241-tap finite-impulse-response low-pass filter with a nominal $1\,\mathrm{Hz}$ cutoff, and decimated to $4\,\mathrm{Hz}$. A 20-point Lagrange interpolator evaluates the fractional delays. Removing samples affected by the filter, interpolation support, and finite TDI path leaves 689904 output samples. The realization uses a fixed random seed. The PRN readout noise and constant ranging biases are both set to zero, while clock and modulation fluctuations remain in their respective measurement channels. Table~\ref{tab:noise-settings} lists the numerical parameters.

\begin{table*}[!t]
\centering\small\renewcommand{\arraystretch}{1.08}
\caption{Parameters of the two-day LISA realization. The quantities $s_a$ and $s_x$ are amplitude scales of the colored spectra in Eqs.~\eqref{eq:acc-asd} and \eqref{eq:optical-asd}. Clock offsets and coupling coefficients specify this realization.}
\label{tab:noise-settings}
\begin{tabular}{@{}p{0.48\linewidth}p{0.46\linewidth}@{}}
\toprule
Quantity & Value \\
\midrule
Nominal arm length & $2.5\times10^9\,\mathrm{m}$ \\
Observation duration & $2\,\mathrm{days}$ \\
Internal / output sampling rate & $20/4\,\mathrm{Hz}$ \\
Optical normalization frequency $\nu_0$ & $3\times10^{14}\,\mathrm{Hz}$ \\
Clock reference frequency $f_c$ & $10^7\,\mathrm{Hz}$ \\
Two modulation frequencies & $2.400/2.401\,\mathrm{GHz}$ \\
Laser-frequency amplitude $s_\nu$ & $30\,\mathrm{Hz}/\sqrt{\mathrm{Hz}}$ \\
Test-mass acceleration scale $s_a$ & $3\times10^{-15}\,\mathrm{m\,s^{-2}}/\sqrt{\mathrm{Hz}}$ \\
Optical-path displacement scale $s_x$ & $15\times10^{-12}\,\mathrm{m}/\sqrt{\mathrm{Hz}}$ \\
Optical-bench displacement scale $s_\Delta$ & $1.5\times10^{-8}\,\mathrm{m}/\sqrt{\mathrm{Hz}}$ \\
Clock fractional-frequency amplitude $s_q$ & $6.320632\times10^{-14}/\sqrt{\mathrm{Hz}}$ at $1\,\mathrm{Hz}$ \\
Modulation amplitudes $s_m^L$, $s_m^R$ & $(5.2\times10^{-14},5.2\times10^{-13})/\sqrt{\mathrm{Hz}}$ at $1\,\mathrm{Hz}$ \\
PRN readout amplitude / constant bias & $s_R=0$, $B_{ij}=0$ \\
RMS initial clock offset & $1.01\times10^{-3}\,\mathrm{s}$ \\
RMS fractional clock-rate offset & $5.05\times10^{-7}$ \\
Spacecraft / MOSA angular amplitude & $10^{-8}/10^{-8}\,\mathrm{rad}/\sqrt{\mathrm{Hz}}$ \\
DWS angular readout amplitude & $(5\times10^{-8}/300)\,\mathrm{rad}/\sqrt{\mathrm{Hz}}$ \\
TTL coupling distribution & Uniform in $[-5.0005,5.0005]\,\mathrm{mm/rad}$ \\
TTL fitting band & $0.01$--$0.98\,\mathrm{Hz}$ \\
\bottomrule
\end{tabular}
\end{table*}

The monochromatic GW signal specified in Sect.~\ref{sec:noise} is propagated through the LISA constellation in this simulation. Its frequency is $1\,\mathrm{mHz}$ and its strain amplitude is $10^{-19}$. The injection and all response-normalized spectra use $(\iota,\psi,\theta,\phi)=(0^\circ,0^\circ,60^\circ,180^\circ)$. The spectral figures mark the resulting signal at its injection frequency.

\subsection{Measurement synthesis and ranging reconstruction}
\begin{figure*}[!tbp]
\centering
\includegraphics[width=.91\linewidth]{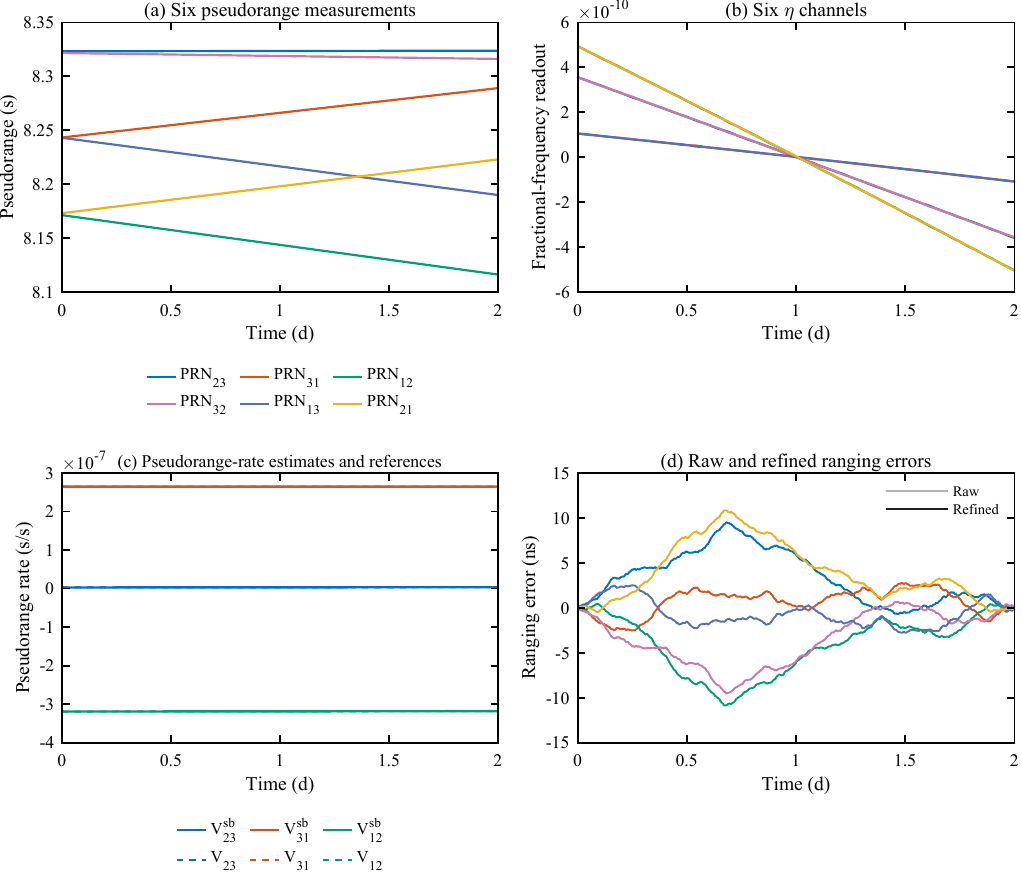}
\caption{Two days of LISA measurement synthesis and ranging reconstruction. (a) Measured pseudoranges $\operatorname{PRN}_{ij}$ in seconds. (b) Six intermediate normalized-frequency $\eta$ channels. (c) Sideband-derived pseudorange rates $V_{ij}^{\rm sb}$ (solid) and affine-clock references $V_{ij}$ (dashed). (d) Original and reconstructed ranging residuals relative to the affine-clock pseudolight times. The original traces use lighter shades of the same link colors. PRN readout noise and constant ranging biases are zero in all panels}
\label{fig:measurements}
\end{figure*}

Figure~\ref{fig:measurements} follows the data from the primitive ranging measurements to the intermediate observables. Panel (a) shows the six one-way pseudoranges, expressed as time differences between the receiving and emitting clocks. Their evolution includes the geometric arm motion and deterministic relative clock drift. The six quantities are $\operatorname{PRN}_{23}$, $\operatorname{PRN}_{31}$, $\operatorname{PRN}_{12}$, $\operatorname{PRN}_{32}$, $\operatorname{PRN}_{13}$ and $\operatorname{PRN}_{21}$ as defined in Eq.~\eqref{eq:v3_prn}. For example, $\operatorname{PRN}_{23}$ is the clock reading at reception on spacecraft 2 minus the clock reading at emission on spacecraft 3, up to ranging noise and bias. The reverse measurement $\operatorname{PRN}_{32}$ uses those clocks in the opposite order. Panel (b) displays the six optical-bench-reduced $\eta$ channels before their combination into TDI. Their secular components originate from the slowly varying heterodyne and orbital terms retained in the measurement model, and do not represent the final GW observable.

Panel (c) compares the sideband estimates $V_{23}^{\rm sb}$, $V_{31}^{\rm sb}$ and $V_{12}^{\rm sb}$ with the affine-clock reference rates $V_{23}$, $V_{31}$ and $V_{12}$. In the sign convention of Eq.~\eqref{eq:v3_prn_sideband_fusion}, $V_{ij}^{\rm sb}\equiv-\dot r_{ij}$, while $V_{ij}=\dot{\mathfrak d}_{ij}^{\rm R}$ is the simulated reference. The estimates and reference curves overlap at the displayed scale. Their different mean values include the relative clock-rate offsets as well as arm evolution. The rates are integrated and combined with the mean ranging level through Eq.~\eqref{eq:v3_prn_sideband_fusion}. Panel (d) compares the original and reconstructed ranging errors after subtracting the same affine-clock pseudolight-time reference. Light and saturated traces identify the original and reconstructed quantities, respectively. With PRN noise and bias disabled, the curves nearly coincide. The residual nanosecond-scale evolution is dominated by the stochastic relative-clock contribution, with additional modulation terms in the sideband reconstruction. It is therefore present even when the PRN readout contribution is zero.

Define the reconstructed timing residual by $\epsilon_{ij}^{\rm rng}=\widetilde{\mathfrak d}_{ij}^{\rm R}-\mathfrak d_{ij}^{\rm R}$. For the vector $(\epsilon_{23}^{\rm rng},\epsilon_{31}^{\rm rng},\epsilon_{12}^{\rm rng},\epsilon_{32}^{\rm rng},\epsilon_{13}^{\rm rng},\epsilon_{21}^{\rm rng})$, the component means are $(3.378,\allowbreak0.681,\allowbreak-4.061,\allowbreak-3.378,\allowbreak-0.681,\allowbreak4.057)\,\mathrm{ns}$, and their standard deviations are $(2.937,\allowbreak1.430,\allowbreak3.266,\allowbreak2.938,\allowbreak1.432,\allowbreak3.265)\,\mathrm{ns}$. These statistics characterize the clock-referenced residual in this realization. In particular, their nonzero means are not injected PRN biases. The pairing of approximately opposite residuals on reversed links reflects their common relative-clock contribution. The reconstruction retains the sideband timing evolution while fixing the integration constant through the original ranging channel.

\subsection{Noise budget and sequential subtraction in the \texorpdfstring{$[P]_{2}^{16}$}{Beacon} observable}
\label{subsec:analytical-spectra}
The analytical curves use the same two ordered paths as the time-domain observable. In the frozen-geometry approximation, define the six complex link weights
\begin{equation}
 P_{ij}(f)=\sum_{k\in\mathcal I_{ij}}\sigma_k\exp(2\pi\mathrm i f\Delta_k),\qquad i\ne j,
 \label{eq:path-frequency-weight}
\end{equation}
where $\mathcal I_{ij}$ contains the positions at which $\eta_{ij}$ enters either branch. The sign $\sigma_k$ includes both the branch and transport signs, and $\Delta_k$ is the accumulated time shift at position $k$. We collect the six weights and their delayed counterparts as
\begin{align}
 \boldsymbol P_0&=(P_{12},P_{23},P_{31}),\nonumber\\*
 \boldsymbol P_{\rm r}&=(P_{13},P_{21},P_{32}),\nonumber\\*
 \boldsymbol U&=(P_{21}e^{2\pi\mathrm i f\overline T_{\!12}^{\rm g}},P_{32}e^{2\pi\mathrm i f\overline T_{\!23}^{\rm g}},\notag\\*
 &\quad{}P_{13}e^{2\pi\mathrm i f\overline T_{\!31}^{\rm g}}),\nonumber\\*
 \boldsymbol V&=(P_{31}e^{2\pi\mathrm i f\overline T_{\!31}^{\rm g}},P_{12}e^{2\pi\mathrm i f\overline T_{\!12}^{\rm g}},\notag\\*
 &\quad{}P_{23}e^{2\pi\mathrm i f\overline T_{\!23}^{\rm g}}).
\end{align}
Here $\overline T_{\!ij}^{\rm g}$ denotes the time average of $R_{ij}/c_0$ over the two-day observation. The frozen response uses these geometric light times, while the time-domain delays retain the reconstructed propagation times. The secondary-noise floor defined in Sect.~\ref{sec:noise} is propagated through the selected TDI combination. For a TDI observable $\mathcal O$ and equal independent one-way noise levels, these contributions are
\begin{align}
 S_{\rm TM}^{\mathcal O}(f)&=S_{y_{\rm acc}}(f)\left(\|\boldsymbol P_0+\boldsymbol U\|^2+\|\boldsymbol P_{\rm r}+\boldsymbol V\|^2\right),\\
 S_{\rm OP}^{\mathcal O}(f)&=S_{y_{\rm op}}(f)\sum_{i\ne j}|P_{ij}|^2,\notag\\*
 S_{\rm sec}^{\mathcal O}&=S_{\rm TM}^{\mathcal O}+S_{\rm OP}^{\mathcal O}.
 \label{eq:secondary-budget}
\end{align}
The terms $\boldsymbol U$ and $\boldsymbol V$ account for the same test-mass fluctuation entering paired measurements. The corresponding clock spectrum is obtained by grouping all coefficients of each independent spacecraft clock. With transfer functions $K_i(f)$ for these three groups,
\begin{equation}
 S_{\rm clk}^{\mathcal O}(f)=S_Q(f)\sum_{i=1}^{3}|K_i(f)|^2.
 \label{eq:clock-budget}
\end{equation}
The three clock coefficients can be written in vector form as
\begin{equation}
 \boldsymbol K=\boldsymbol A_+\odot\boldsymbol P_0+
 (\boldsymbol A_--\boldsymbol B_-)\odot\boldsymbol P_{\rm r}+
 \boldsymbol B_-\odot\boldsymbol V,
 \label{eq:clock-path-weight}
\end{equation}
where $\odot$ denotes componentwise multiplication.
For laser frequency offsets $\delta\nu_{ij}$ on benches $ij$, the normalized offset difference and the nominal beat coefficient in Eq.~\eqref{eq:v3_normalized_beat_coefficients} are
\[
\begin{aligned}
 a_{ij}^{\rm off}&=\frac{\delta\nu_{ji}-\delta\nu_{ij}}{f_{\rm c}},\\
 \alpha_{ij}^{(0)}&=a_{ij}^{\rm off}
  +\frac{y_i-y_j}{\lambda(1+y_i)(1+y_j)},
\end{aligned}
\]
where $y_i$ and $y_j$ are the fractional clock-rate offsets in Eq.~\eqref{eq:v3_affine_clock_map} and $\lambda=f_{\rm c}/\nu_0$. The assigned laser frequency offsets are
\[
\begin{aligned}
(\delta\nu_{12},\delta\nu_{23},\delta\nu_{31})&=(8.1,9.2,10.3)\,\mathrm{MHz},\\
(\delta\nu_{13},\delta\nu_{21},\delta\nu_{32})&=(1.4,-9.5,-11.6)\,\mathrm{MHz}.
\end{aligned}
\]

For the clock noise before calibration, we use $\boldsymbol A_+=(a_{12}^{\rm off},a_{23}^{\rm off},a_{31}^{\rm off})$ and $\boldsymbol A_-=(a_{13}^{\rm off},a_{21}^{\rm off},a_{32}^{\rm off})$.
The local reference beats enter through $\boldsymbol B_-=(b_{13},b_{21},b_{32})/f_{\rm c}$, with $b_{ij}$ defined in Eq.~\eqref{eq:v3_beat_carrier_ref}.
For the modulation noise after calibration, we obtain $\boldsymbol K_{\rm eff}$ from Eq.~\eqref{eq:clock-path-weight} by replacing each $a_{ij}^{\rm off}$ in $\boldsymbol A_\pm$ with $\alpha_{ij}^{(0)}-\langle V_{ij}^{\rm sb}\rangle/\lambda$ and leaving $\boldsymbol B_-$ unchanged.
Here $\langle V_{ij}^{\rm sb}\rangle$ is the mean of the sideband-derived pseudorange rate over the retained samples.
With the left-chain modulation spectrum in Eq.~\eqref{eq:clock-mod-asd}, the residual reference is $S_{\rm mod}^{\mathcal O}=S_{M^L}\|\boldsymbol K_{\rm eff}\|^2$.
Grouping by common clock or modulation channel preserves the correlations among repeated occurrences along the path.

For the reference TTL envelope, the angular amplitude and coupling scale give
\begin{align}
 &\sqrt{S_{\rm TTL,ref}^{\mathcal O}(f)}=
 \frac{2\pi f}{c_0}\sqrt{\sum_{i\ne j}|P_{ij}|^2}
 \notag\\*
 &\quad{}\times\sqrt{1+\left(\frac{0.8\,\mathrm{mHz}}{f}\right)^4}
 \sqrt{s_{\rm SC}^2+s_{\rm M}^2}\,\frac{2\Gamma_{\max}}{\sqrt3}.
 \label{eq:ttl-budget}
\end{align}
Here $s_{\rm SC}$ and $s_{\rm M}$ are the spacecraft and MOSA angular amplitude scales, and $\Gamma_{\max}$ is the bound of the uniform coupling distribution. The factor $\Gamma_{\max}/\sqrt3$ is its standard deviation, while the factor 2 combines the two angular directions and the receive/transmit contributions. This is the ensemble-style envelope used for the reference curve. It is not the exact covariance spectrum for the particular fitted coefficient realization, and it uses the yaw knee for both angular terms.

Independent contributions are added as power spectra. The displayed reference curves are $\sqrt{S_{\rm sec}^{\mathcal O}+S_{\rm TTL,ref}^{\mathcal O}+S_{\rm clk}^{\mathcal O}}$, $\sqrt{S_{\rm sec}^{\mathcal O}+S_{\rm TTL,ref}^{\mathcal O}}$, and $\sqrt{S_{\rm sec}^{\mathcal O}+S_{\rm mod}^{\mathcal O}}$. No PRN-noise term is added to these curves. To form the directional response we retain the relative minus sign between the plus and cross terms in Eq.~\eqref{eq:link-gw-response}. With the positive delay phase of Eq.~\eqref{eq:path-frequency-weight}, the factor multiplying the cross response relative to the plus phase is $-\exp[\mathrm i(\varphi_\times-\varphi_+)]$. The directional equivalent-strain representation divides the ASD by the absolute plus/cross response of the same combination, with the same source angles as the injected monochromatic signal~\cite{Wang2021Sensitivity,Wang2023Sensitivity}.

The simulated spectra are evaluated from the full retained record to preserve the low-frequency resolution of the two-day observation. The high-order cosine taper used in the spectral calculation is
\begin{align}
 w_n={}&\frac{35}{128}-\frac{7}{16}\cos\chi_n
       +\frac{7}{32}\cos2\chi_n\notag\\*
 &\quad{}-\frac{1}{16}\cos3\chi_n
       +\frac{1}{128}\cos4\chi_n,\nonumber\\*
 \chi_n={}&\frac{2\pi(n+1/2)}{N}.
 \label{eq:spectral-window}
\end{align}
Here $n=0,\ldots,N-1$ and $N$ is the number of retained output samples. At positive frequencies below Nyquist, the one-sided periodogram of an output stream $y_n$ is
\begin{align}
 \widehat S_y(f_k)&=\frac{2|\operatorname{DFT}[w_ny_n]_k|^2}
 {f_{\rm d}\sum_nw_n^2},\nonumber\\*
 f_k&=\frac{kf_{\rm d}}{N}.
 \label{eq:periodogram}
\end{align}

The window-power normalization preserves the noise spectral level. For display, powers are averaged within 1600 logarithmically spaced bins between $10^{-4}$ and $1\,\mathrm{Hz}$, omitting empty bins, before taking the square root. Within $0.95$--$1.05\,\mathrm{mHz}$, the unbinned periodogram points are retained to display the injected line at full frequency resolution. The band-integrated statistics below use the unbinned periodograms. This spectral taper is distinct from the cosine window used for TTL coefficient estimation in Eq.~\eqref{eq:v3_ttl_window}.

\begin{figure*}[!tbp]
\centering
\includegraphics[width=.94\linewidth]{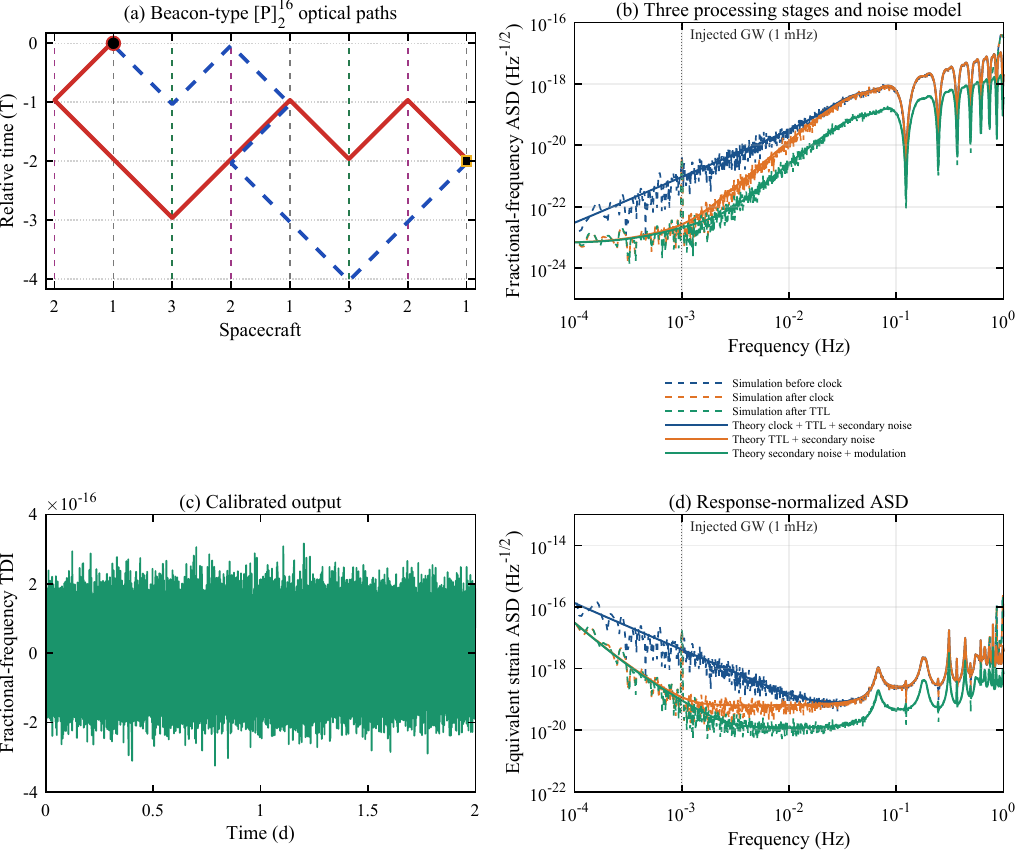}
\caption{The $[P]_{2}^{16}$ Beacon-type observable for the two-day LISA realization. (a) Ordered geometric paths, with relative time in units of the nominal arm light time $T$. (b) Fractional-frequency ASDs at the three processing stages and the analytical noise budgets defined in Sect.~\ref{subsec:analytical-spectra}. Solid curves are analytical and dashed curves are simulated. (c) Final output after laser-noise suppression by TDI, clock calibration, and TTL subtraction across the two-day record. (d) The same spectra divided by the directional response for $(\iota,\psi,\theta,\phi)=(0^\circ,0^\circ,60^\circ,180^\circ)$. The vertical dotted line marks the injected $1\,\mathrm{mHz}$ GW signal. The equivalent-strain normalization is not a sky average}
\label{fig:tdi}
\end{figure*}

The numerical example uses the 16-link modified second-generation Beacon-type combination $[P]_{2}^{16}$ in the classification of Ref.~\cite{Wang2023Sensitivity}. Its geometric paths were introduced in Fig.~\ref{fig:tdi-path} and are repeated in Fig.~\ref{fig:tdi}(a) to identify the observable used in the stage comparison. All three stages use the same optical measurements and reconstructed delays. The stages are distinguished by clock calibration and subsequent fitted TTL subtraction.

In panel (b), the blue curves show the output before clock calibration, the orange curves show the clock-calibrated output, and the green curves show the output after TTL subtraction. The solid curves give the corresponding analytical budgets, while the dashed curves show the numerical ASDs. Clock calibration removes the dominant millihertz clock contribution. TTL subtraction has its clearest effect at higher frequencies, where angular motion coupled to path length raises the clock-calibrated spectrum above the secondary-noise level. The main spectral levels and the high-frequency transfer minima agree with the analytical calculation. The lowest-frequency bins retain the fluctuations expected from the small number of independent Fourier modes, and the TTL reference is an ensemble envelope rather than the exact covariance of the injected coefficients. Both effects limit point-by-point agreement at the low-frequency end.

Panel (c) displays the final time series after TDI laser-noise suppression, clock calibration, and TTL subtraction. It covers the two-day simulation following boundary trimming and mean removal. Only the displayed time-series points are thinned for graphical clarity. The spectra use all retained samples. Panel (d) expresses the same data as an equivalent strain ASD using the directional transfer response of the same single source used in panel (b). Peaks associated with weak response therefore appear in both the analytical and numerical representations. The vertical marker indicates the injected frequency. Figure~\ref{fig:line-detail} resolves its neighbourhood on a linear frequency axis.

\begin{table*}[!t]
\centering\small\renewcommand{\arraystretch}{1.08}
\caption{Band-integrated RMS fractional-frequency output of $[P]_{2}^{16}$. The values include all signals and residual noises present at each stage of this single realization.}
\label{tab:stage-results}
\begin{tabular}{@{}lccc@{}}
\toprule
Frequency band & Before clock calibration & After clock calibration & After TTL subtraction\\
\midrule
$2$--$5\,\mathrm{mHz}$ & $3.7506\times10^{-22}$ & $4.4325\times10^{-23}$ & $1.0409\times10^{-23}$\\
$10$--$100\,\mathrm{mHz}$ & $1.6370\times10^{-19}$ & $1.6168\times10^{-19}$ & $3.1385\times10^{-20}$\\
\bottomrule
\end{tabular}
\end{table*}

Table~\ref{tab:stage-results} quantifies the subtraction using the square root of the integrated one-sided power spectrum over two bands away from the injected frequency. Clock calibration reduces the $2$--$5\,\mathrm{mHz}$ RMS output by a factor of $8.46$. In the $10$--$100\,\mathrm{mHz}$ band, clock calibration changes the total output only slightly, whereas subsequent TTL subtraction reduces it by a factor of $5.15$. These ratios measure the total output at successive stages and are not isolated-noise rejection factors.

For this observable, the fit retains 16 identifiable TTL coefficients after equivalent template columns have been combined. The weighted design matrix has a condition number of $2.79$. Comparison with the injected coefficient combinations gives an RMS error of $3.35\times10^{-5}\,\mathrm{m/rad}$ and a maximum absolute error of $7.25\times10^{-5}\,\mathrm{m/rad}$. The injected values enter this diagnostic only, whereas the fit uses the clock-calibrated data and DWS templates. The two-day simulation thus checks the complete sequence from correlated primitive measurements to a calibrated TDI output, including the residual effects of noisy angular templates and finite-record coefficient estimation.

\subsection{Directional sensitivity and clock noise for 45 representative TDI combinations}
\label{subsec:catalogue-comparison}
We use 45 representative geometric TDI combinations to illustrate the dependence of the GW response and clock-noise transfer on the choice of optical paths. The sample includes 3, 4 and 38 combinations with 12, 14 and 16 one-way measurement terms, respectively. In our earlier work~\cite[Table~VII and Fig.~6]{Wang2023Sensitivity}, we grouped these combinations into eleven classes according to their sky- and polarization-averaged sensitivities in the equal-arm approximation. The two Michelson observables share a sensitivity curve and give the best overall performance in that comparison. The combinations generated by the fully symmetric Sagnac observable $\zeta$ have a weak long-wavelength GW response. For an individual source, the six projected GW signals enter coherently with the path weights $P_{ij}$, so two observables with the same averaged sensitivity can give different outputs.

Table~\ref{tab:catalogue} compares these 45 combinations at $1\,\mathrm{mHz}$ for the source and the two-day mean LISA geometry of the simulation. For each combination, $|\mathcal R_{\rm GW}|$ is the magnitude of the fractional-frequency response per unit strain. The directional equivalent noise ASD is $h_{\rm n}=\sqrt{S_{\rm sec}+S_{\rm mod}}/|\mathcal R_{\rm GW}|$, using the analytical noise budget after clock and TTL subtraction from Sect.~\ref{subsec:analytical-spectra}. The two clock-transfer columns express the pre-calibration clock ASD and the post-calibration modulation ASD in units of the secondary-noise ASD of the same combination. The common normalization removes an overall gain applied to both signal and noise. All entries use the same optical frequency offsets, clock and modulator spectra, and spacecraft labelling.

\begin{table*}[!t]
\centering\small
\caption{The 45 representative geometric TDI combinations, grouped by equal-arm sensitivity class~\cite{Wang2023Sensitivity}. The three numerical columns are evaluated here for the specified source at $1\,\mathrm{mHz}$. Ranges give the smallest and largest member values, with coincident rounded values listed once. $h_{\rm n}$ is in units of $10^{-19}\,\mathrm{Hz}^{-1/2}$. Subscripts identify members of a family. Superscripts count the one-way measurement terms in both paths combined, including repeated uses of a directed link.}
\label{tab:catalogue}
\setlength{\tabcolsep}{4pt}
\begin{tabularx}{\linewidth}{@{}r>{\raggedright\arraybackslash}Xccc@{}}
\toprule
Class & TDI combinations & $h_{\rm n}$ & $\sqrt{S_{\rm clk}/S_{\rm sec}}$ & $\sqrt{S_{\rm mod}/S_{\rm sec}}$\\
\midrule
1 & $[\alpha]^{12}_{1,2}$, $[U]^{14}_{1,2}$, $[EP]^{14}_{1}$, $[T]^{16}_{1\text{--}8,\,11,\,16}$ & 5.02--7.96 & 38.2--42.2 & 0.114--0.124 \\
2 & $[\alpha]^{12}_{3}$, $[EP]^{14}_{2}$, $[T]^{16}_{9,\,12,\,14,\,15,\,18,\,19}$ & 11.7--815 & 38.4--42.3 & 0.115--0.125 \\
3 & $[X]^{16}_{1,2}$ & 0.840 & 30.1 & 0.0853 \\
4 & $[U]^{16}_{1\text{--}3}$ & 0.855 & 40.4 & 0.109 \\
5 & $[E]^{16}_{1,2}$, $[P]^{16}_{1,2}$ & 0.918--0.930 & 40.6--44.7 & 0.112--0.122 \\
6 & $[U]^{16}_{4}$ & 2.16 & 39.6 & 0.117 \\
7 & $[U]^{16}_{5,6}$ & 3.95--4.01 & 40.1 & 0.119 \\
8 & $[PE]^{16}_{1,2}$ & 13.8--14.4 & 40.4 & 0.120 \\
9 & $[PE]^{16}_{3}$ & 4.77 & 40.1 & 0.119 \\
10 & $[PE]^{16}_{4}$ & 4.85 & 40.4 & 0.120 \\
11 & $[PE]^{16}_{5\text{--}10}$ & 10.2--17.2 & 39.4--41.4 & 0.118--0.123 \\
\bottomrule
\end{tabularx}
\end{table*}

For this source, $[X]^{16}_{1}$ has the largest directional gain, $1.86\times10^{-3}$, and $[\alpha]^{12}_{3}$ has the smallest, $2.04\times10^{-6}$. The two Michelson combinations also give the lowest equivalent noise ASD, $8.40\times10^{-20}\,\mathrm{Hz}^{-1/2}$. The three class-4 Relay combinations follow at $8.55\times10^{-20}\,\mathrm{Hz}^{-1/2}$. The Beacon example $[P]^{16}_{2}$ gives $9.30\times10^{-20}\,\mathrm{Hz}^{-1/2}$, close to Michelson in equivalent strain despite its smaller fractional-frequency gain of $2.26\times10^{-4}$. Four $\zeta$-type combinations, $[\alpha]^{12}_{3}$, $[EP]^{14}_{2}$ and $[T]^{16}_{12,15}$, share the largest equivalent noise ASD to the precision shown, $8.15\times10^{-17}\,\mathrm{Hz}^{-1/2}$.

Before clock calibration the clock ASD ranges from 30.1 times the secondary-noise ASD for the Michelson pair to 44.7 times that ASD for $[P]^{16}_{1,2}$. With the sideband correction, the leading oscillator term cancels under the closure condition in Eq.~\eqref{eq:v3_clock_closure}. The clock-transfer budget then retains the modulation term $S_{\rm mod}$~\cite{Luo2026GeometricClock}. Its ASD is lowest relative to the secondary noise for the Michelson pair (0.0853), and reaches 0.125 for $[T]^{16}_{18}$. The ratio of the pre-calibration clock ASD to the post-calibration modulation ASD is largest for the three class-4 Relay combinations (371). It is 353 for $[X]^{16}_{1}$ and 368 for $[P]^{16}_{2}$. These ratios compare two specified noise contributions. The residual oscillator noise in a time-dependent realization also depends on the delay and beat-frequency errors.

\begin{figure}[!tbp]
\centering\includegraphics[width=1.0\linewidth]{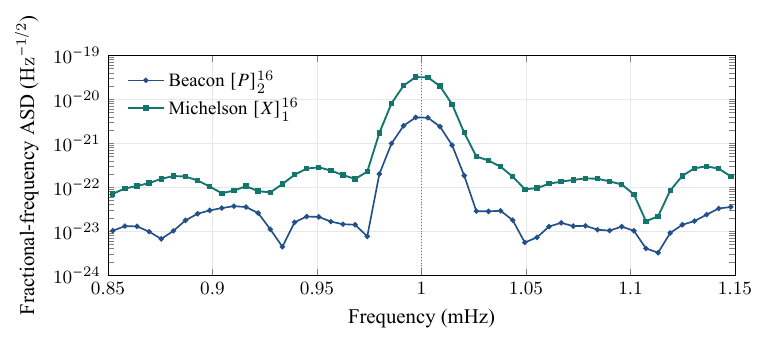}
\caption{Calibrated fractional-frequency ASDs of $[P]^{16}_{2}$ and $[X]^{16}_{1}$ around the same $1\,\mathrm{mHz}$ injection. The dotted line marks the injected frequency and the symbols show individual Fourier bins. The common vertical scale preserves the difference in both absolute line height and \mbox{surrounding noise}}
\label{fig:line-detail}
\end{figure}

Figure~\ref{fig:line-detail} compares the Beacon and Michelson outputs formed from the same simulated optical and auxiliary measurements. Both combinations use the same window and the full retained record after clock calibration and TTL subtraction. At the Fourier bin nearest the injection ($0.99724\,\mathrm{mHz}$), the Michelson ASD is $3.20\times10^{-20}\,\mathrm{Hz}^{-1/2}$ and the Beacon ASD is $3.88\times10^{-21}\,\mathrm{Hz}^{-1/2}$. Their ratio, 8.26, is close to the ratio of their directional gains, 8.23. The local noise levels also differ. Dividing each bin amplitude by its own median ASD over $0.05\leq |f-f_{\rm GW}|\leq0.15\,\mathrm{mHz}$ gives line contrasts of 263 for Michelson and 300 for Beacon. The higher absolute Michelson peak and the comparable prominence of both lines relative to their local noise are thus consistent in this realization.

\begin{table*}[!t]
\centering\small
\caption{Validation of six TDI observables in the two-day LISA simulation. The amplitude ratios use the calibrated output with the injection present (On) and the difference between the outputs with and without the injection (On$-$Off). Both are normalized to $A_{\rm GW}=10^{-19}$. The TTL columns give the number of identifiable coefficient combinations and their RMS error in $10^{-5}\,\mathrm{m/rad}$. The last six columns compare simulated and predicted RMS fractional frequencies in each band. Differences are relative to the prediction. The TTL and broadband results use the simulation with the injection present.}
\label{tab:validation}
\setlength{\tabcolsep}{2.8pt}
\renewcommand{\arraystretch}{1.13}
\begin{tabular*}{\linewidth}{@{\extracolsep{\fill}}lcccccccccc@{}}
\toprule
 & \multicolumn{2}{c}{$\widehat A_{\rm GW}/A_{\rm GW}$} & \multicolumn{2}{c}{TTL fit} & \multicolumn{3}{c}{$2$--$5\,\mathrm{mHz}$ ($10^{-23}$)} & \multicolumn{3}{c}{$10$--$100\,\mathrm{mHz}$ ($10^{-20}$)}\\
\cmidrule(lr){2-3}\cmidrule(lr){4-5}\cmidrule(lr){6-8}\cmidrule(l){9-11}
Combination & On & On$-$Off & Count & Error & Simulated & Predicted & Diff. (\%) & Simulated & Predicted & Diff. (\%)\\
\midrule
$[\alpha]^{12}_{1}$ & 1.02584 & 1.00093 & 24 & 2.38 & 9.8596 & 9.8445 & $+0.15$ & 1.9624 & 1.9976 & $-1.76$\\
$[U]^{14}_{1}$      & 1.02615 & 1.00093 & 24 & 3.32 & 6.6083 & 6.5698 & $+0.59$ & 2.2278 & 2.2389 & $-0.50$\\
$[U]^{16}_{1}$      & 0.99994 & 0.99999 & 16 & 2.34 & 4.1615 & 4.2013 & $-0.95$ & 2.5663 & 2.5816 & $-0.59$\\
$[E]^{16}_{1}$      & 0.99643 & 0.99988 & 16 & 2.26 & 2.1092 & 2.0541 & $+2.68$ & 3.0400 & 3.0769 & $-1.20$\\
$[X]^{16}_{1}$      & 1.00054 & 0.99998 & 12 & 1.81 & 5.6510 & 5.3687 & $+5.26$ & 2.2372 & 2.2804 & $-1.89$\\
$[P]^{16}_{2}$      & 0.99547 & 0.99983 & 16 & 3.35 & 1.0409 & 0.9951 & $+4.61$ & 3.1385 & 3.1567 & $-0.58$\\
\bottomrule
\end{tabular*}
\end{table*}

\subsection{Software validation with a common signal injection}
\label{subsec:software-validation}

We first checked the transfer functions used in Table~\ref{tab:catalogue}. Starting from the two ordered branches of each combination, a separate Python implementation accumulates the signed light times and constructs the six complex weights in Eq.~\eqref{eq:path-frequency-weight}. We compared the MATLAB and Python results at $1\,\mathrm{mHz}$ for the directional gain, the secondary-noise ASD, the clock ASD before calibration, the modulation ASD after calibration and the equivalent strain ASD. With the same mean geometry, source projections and noise parameters, the largest relative difference in magnitude among the 225 comparisons was below $2\times10^{-12}$.

To check the relative sign of the two polarizations independently of the complex response calculation, we evaluated the real cosines in Eq.~\eqref{eq:link-gw-response} at the shifted times along each branch. For a unit strain in the frozen geometry, we sampled one cycle at 256 equally spaced phases. Multiplying the RMS of the difference between the two branches by $\sqrt{2}$ gave a gain that agreed with the magnitude of the complex response to within $10^{-11}$ in relative terms for all 45 combinations considered here.

We then tested GW signal recovery with time-dependent delays for six of the 45 combinations. In the order shown in Table~\ref{tab:validation}, they are Sagnac $[\alpha]^{12}_{1}$, Relay $[U]^{14}_{1}$ and $[U]^{16}_{1}$, Monitor $[E]^{16}_{1}$, Michelson $[X]^{16}_{1}$ and Beacon $[P]^{16}_{2}$. For each combination, we repeated the clock correction and TTL fit using the same two days of intermediate observables and angular measurements.

Table~\ref{tab:validation} reports the TTL fit errors and the recovered strain amplitude $\widehat A_{\rm GW}$. Since the injection falls between two Fourier bins in Fig.~\ref{fig:line-detail}, we evaluated the Fourier sum of the tapered output at $f_{\rm GW}$ itself. We multiplied its magnitude by $2/\sum_n w_n$ to account for the coherent response of the taper in Eq.~\eqref{eq:spectral-window} and divided by the directional gain $|\mathcal R_{\rm GW}|$ of the selected combination.

The relative deviations from the injected amplitude range from $-0.45\%$ for $[P]^{16}_{2}$ to $+2.61\%$ for $[U]^{14}_{1}$. The Michelson and Beacon amplitudes differ from the injected value by $+0.05\%$ and $-0.45\%$, respectively, despite the factor of eight between their peak heights in Fig.~\ref{fig:line-detail}.

To separate the response to the injection from noise at the same frequency, we repeated the simulation with the GW signal set to zero, keeping the orbit and random noise streams fixed. We reconstructed the delays, calibrated the clocks and fitted the TTL coefficients separately in the two runs. For each combination we subtracted the calibrated time series before evaluating the Fourier amplitude. All six paired estimates agree with the injected amplitude to within $0.1\%$. The largest absolute relative deviation again occurs for $[U]^{14}_{1}$ and falls from $2.61\%$ to $0.0935\%$. The paired comparison tests the response of the full processing chain to a known signal. It requires a matched noise realization available only in simulation.

For the broadband test we integrated the unbinned periodogram in Eq.~\eqref{eq:periodogram} and the corresponding analytical spectrum $S_{\rm sec}^{\mathcal O}+S_{\rm mod}^{\mathcal O}$ by the trapezoidal rule on the same Fourier grid. The square roots of the integrals give the two RMS values in each band. The largest absolute relative differences were $5.26\%$ over $2$--$5\,\mathrm{mHz}$ and $1.89\%$ over $10$--$100\,\mathrm{mHz}$. The lower band lies below the TTL fitting interval. The upper band lies within it and therefore also reflects the fit to these data. All six outputs share one noise realization and one source direction. The differences in Table~\ref{tab:validation} do not establish statistical uncertainties across realizations.

\section{Conclusions}\label{sec:conclusion}
\begingroup\interlinepenalty=10000
We have developed TriPre-GW to simulate and preprocess data from triangular space-based GW detectors. The framework uses a common timing convention from measurement synthesis to calibrated TDI observables. Doppler-weighted delays connect the phase and normalized-frequency descriptions.\par\endgroup

Our preprocessing algorithm applies to all geometric TDI combinations. For each combination, the two ordered optical paths specify how to combine the science measurements, relay the clock differences and propagate the angular templates. Changing the paths leaves the measurement model and calibration procedures unchanged.

TriPre-GW accepts orbital and instrumental inputs for LISA, Taiji and TianQin. For the LISA example, we compared the GW response and noise transfer of 45 representative combinations and tested signal recovery for six of them. The two-day simulation covers one source direction and one noise realization. Longer simulations with different sources and noise realizations will allow us to quantify the spread in recovered amplitudes.

\backmatter
\section*{Statements and Declarations}
\begingroup\interlinepenalty=10000\noindent\textbf{Acknowledgments}\enspace
This work was supported by the National Key R\&D Program of China under Grant No.~2022YFC2204602 and by the National Natural Science Foundation of China under Grant No.~12405060.\par\endgroup

\medskip
\noindent\textbf{Competing interests}\enspace
The authors declare that they have no financial or non-financial interests related to this work.

\medskip
\begingroup\interlinepenalty=10000\noindent\textbf{Data and code availability}\enspace
The numerical data underlying the figures and the custom analysis code that support the findings of this article are available from the corresponding author upon reasonable request.\par\endgroup

\medskip\noindent\textbf{Use of AI tools}\enspace
OpenAI Codex assisted with manuscript preparation and the development of scripts for the software validation in Sect.~\ref{subsec:software-validation}.

\bibliography{references}
\end{document}